\documentclass[letterpaper,11pt]{article}

\usepackage[margin=1in]{geometry}
\usepackage[utf8]{inputenc}

\usepackage{amsmath}
\usepackage{mathtools}
\usepackage{amssymb}
\usepackage{amsthm}
\usepackage{tikz}
\usepackage{subcaption}
\usepackage{enumitem}

\usepackage{calrsfs}
\DeclareMathAlphabet{\pazocal}{OMS}{zplm}{m}{n}

\usetikzlibrary{matrix}
\usetikzlibrary{decorations.pathreplacing, fadings, decorations.markings}

\newtheorem{theorem}{Theorem}
\newtheorem{lemma}{Lemma}

\newtheorem{proposition}[theorem]{Proposition}

\theoremstyle{definition}
\newtheorem{definition}{Definition}

\newtheorem{problem}{Problem}
\newtheorem{example}{Example}
\newtheorem{fact}{Fact}

\usepackage{thmtools}
\usepackage{thm-restate}  

\usepackage{algorithm}
\usepackage[noend]{algorithmic}

\usepackage{xspace}
\usepackage{bbm}

\usepackage{accents}
\usepackage{todonotes}

\makeatletter
\renewcommand*\env@matrix[1][\arraystretch]{%
  \edef\arraystretch{#1}%
  \hskip -\arraycolsep
  \let\@ifnextchar\new@ifnextchar
  \array{*\c@MaxMatrixCols c}}
\makeatother

\newcommand{\var}{\mathit{var}}
\newcommand{\OrEstimateSample}{\textup{{EstimateUnion}}}
\newcommand{\AndEstimateSample}{\textup{{EstimateProduct}}}

\newcommand{\approxMCDNNFcore}{\textup{CounterCore}}
\newcommand{\approxMCDNNF}{\textup{CanonicalCounter}}

\newcommand{\nSamples}{m}
\newcommand{\tree}{\mathit{tree}}

\newcommand{\prev}{\mathit{children}}
\newcommand{\children}{\mathit{children}}
\newcommand{\lcsn}{\mathit{lcsn}}

\newcommand{\Aa}{\mathcal{A}}
\newcommand{\Au}{\mathcal{A}_u}
\newcommand{\As}{\mathcal{A}^{s}_u}
\newcommand{\stree}{\mathit{stree}}
\newcommand{\cut}{\mathit{cut}}
\newcommand{\merge}{\mathit{merge}}
\newcommand{\Iv}{I_V}
\newcommand{\eh}{\mathit{eh}}
\newcommand{\cache}{\textup{cache}}

\newcommand{\Ex}{\mathbb{E}}

\newcommand{\calE}{\mathcal{E}}
\newcommand{\calF}{\mathcal{F}}
\newcommand{\calP}{\mathcal{P}}

\newcommand{\calA}{\mathcal{A}}

\newcommand{\supp}{\mathit{supp}}
\newcommand{\blocks}{\mathsf{B}}
\newcommand{\extP}{\widetilde{\calP}}
\newcommand{\nsnt}{m}
\newcommand{\mods}{\mathit{models}}
\newcommand{\threshold}{\theta}
\newcommand{\median}{\textup{median}}
\newcommand{\reduce}{\textup{reduce}}

 \usepackage{setspace}
\let\Algorithm\algorithm
\renewcommand\algorithm[1][]{\Algorithm[#1]\setstretch{1.2}}

\usepackage[most]{tcolorbox}
\usepackage[customcolors]{hf-tikz}
\usetikzlibrary{calc,patterns}

\usepackage{url}
\allowdisplaybreaks

\usepackage{xcolor}

\definecolor{leancolor}{RGB}{0,90,150}

\newif\ifleanrefcomments \leanrefcommentstrue
\newcommand{\leanrefcaveat}[1]{\if\relax\detokenize{#1}\relax\else\ \textit{(#1)}\fi}
\newcommand{\leanref}[3][]{%
  \par}

\begin{document}

\newcommand\randomAuthor{}
\renewcommand\randomAuthor{\thanks{The authors decided to forgo the old convention of alphabetical ordering of authors in favor of a randomized ordering, denoted by \textcircled{r}. The publicly verifiable record of the randomization is available at
	\protect \url{https://www.aeaweb.org/journals/policies/random-author-order/search}
	}} 

\title{Towards Practical FPRAS for \#DNNF\randomAuthor}

\author{Alexis de Colnet$^1$ \and \textcircled{r} \and Kuldeep S. Meel$^2$}
\date{\small
$^1$Leiden University, The Netherlands \\ $^2$University of Toronto, Canada and Georgia Institute of Technology, USA}

\maketitle

\begin{abstract}
Given a circuit $\varphi$ in Decomposable Negation Normal Form (DNNF), the problem of \#DNNF is to count the number of satisfying assignments of $\varphi$. DNNF is one of the most succinct representations that support polynomial-time satisfiability, and \#DNNF is \#P-hard. Whether there exists a fully polynomial-time randomized approximation scheme (FPRAS) for \#DNNF was settled only recently by de Colnet and Meel~\cite{deColnetMeel24}, via a reduction to counting the support of multilinear homogeneous $(+,\times)$ programs. The runtime of their FPRAS, however, is $O(n^{43}|\varphi|^{28}\varepsilon^{-4}\log(1/\delta))$ for a DNNF circuit $\varphi$ over $n$ variables, which is far from practical.

In this work, we design a new FPRAS for \#DNNF that, for a DNNF circuit $\varphi$ over $n$ variables, not necessarily smooth, runs in time $O\big(n|\varphi|^3(\varepsilon^{-2}\log|\varphi| + n)\log(1/\delta)\big)$.  Our algorithm addresses three bottlenecks of the prior approach. First, the prior approach combined the estimates at $\times$ nodes deterministically, which let the errors compound and forced a depth reduction of the program, a rounding of the estimates, and a union bound over exponentially many histories of the algorithm. We instead run a fresh median-of-means estimator at every node, $+$ and $\times$ alike, so that the errors are re-centered and never compound. The analysis of the resulting dependencies relies on a coupling with a \emph{spirited} algorithm and on a layered decomposition of these dependencies. Second, the prior approach required the circuit to be smooth, and smoothing blows up the size of the circuit by a factor of $n$, which then propagates into every factor of the runtime. We handle non-smooth circuits at no asymptotic cost, by attaching atomic, exactly sampleable \emph{block leaves} that stand for the missing variables. Third, we introduce a caching scheme for the membership checks, which dominate the runtime once the other two bottlenecks are removed; the cache must be indexed by the projection of a sampled monomial onto the variables of each node. 
\end{abstract}

\section{Introduction}\label{sec:introduction}

In this paper, we focus on the following counting problem:

\begin{problem}[\#DNNF]
	Given a circuit $\varphi$ in Decomposable Negation Normal Form (DNNF) over $n$ variables, count the number of assignments over inputs for which $\varphi$ evaluates to $1$. Notationally, we are interested in computing $|\mods(\varphi)|$.
\end{problem}

\#DNNF is \#P-complete via a simple reduction from counting models of a formula in disjunctive normal form, and consequently, there has been an interest in determining whether there exists a polynomial-time randomized approximation scheme. Formally, we are interested in an $(\varepsilon,\delta)$-approximation, wherein we say that a random variable $Y$ is an $(\varepsilon,\delta)$-approximation of $c$ if $\Pr[(1-\varepsilon)c \leq Y \leq (1+\varepsilon)c] \geq 1-\delta$. A \emph{fully polynomial-time randomized approximation scheme} (FPRAS) is an algorithm that, for every $\varepsilon > 0$ and $\delta \in (0,1)$, returns an $(\varepsilon,\delta)$-approximation in time polynomial in the input size, $1/\varepsilon$, and $\log(1/\delta)$. We now briefly summarize the history of prior work.

Gore, Jerrum, Kannan, Sweedyk, and Mahaney~\cite{KSM95,GoreJKSM97} initiated the study of approximation schemes for such counting problems and sought to generalize the Monte Carlo sampling technique pioneered by Karp and Luby. Their method yielded algorithms with {\em quasi-polynomial} runtime, i.e., running time $\exp(\mathrm{polylog}(|\varphi|))$ for \#DNNF. Any non-trivial progress eluded the community until the breakthrough of Arenas, Croquevielle, Jayaram, and Riveros~\cite{ArenasCJR21}, which resulted in the first FPRAS for counting problems over regular languages, namely \#NFA. Subsequent work by the same authors~\cite{ArenasCJR21a} also demonstrated FPRASes for non-deterministic tree automata as well as for structured DNNF \cite{PD08}, but the question of whether there exists an FPRAS for \#DNNF remained open. At last, de Colnet and Meel~\cite{deColnetMeel24} provided the first FPRAS for \#DNNF. It is worth highlighting that, while de Colnet and Meel succeeded in establishing the existence of an FPRAS, its runtime leaves a lot to be desired: for a DNNF circuit $\varphi$ over $n$ variables, the runtime is $O\big(n^{43}|\varphi|^{28}\varepsilon^{-4}\log(1/\delta)\big)$, which is far from practical. This bound is obtained by smoothing $\varphi$, which gives a $(+,\times)$ program of size $O(n|\varphi|)$, followed by depth reduction, which squares the size, and by their algorithm, which runs in time $O\big(n^{15}|\calP|^{14}\varepsilon^{-4}\log(1/\delta)\big)$ on a multilinear homogeneous program $\calP$ of degree $n$ and depth at most $3\lceil\log_2 n\rceil$.

At this point, it is worth asking whether there exists a {\em practical} FPRAS for \#DNNF. Theoretical computer science is full of FPRASes whose runtime complexities are far from practice, and therefore, it is fair to ask whether such a pursuit has any chance of success. To this end, we are inspired by the progress in the case of \#NFA: the first FPRAS of Arenas et al.~\cite{ArenasCJR21} had runtime $\tilde{O}(n^{17}m^{17}\varepsilon^{-14}\log(\delta^{-1}))$, where $m$ is the number of states of the automaton and $n$ is the word length. This was subsequently improved by Meel, Chakraborty, and Mathur~\cite{MeelCM24} to $\tilde{O}((n^{10}m^2 + n^6m^3)\varepsilon^{-4}\log^2(\delta^{-1}))$, and ultimately to $\tilde{O}(n^2m^3\varepsilon^{-2}\log(\delta^{-1}))$, which is sub-quadratic in the cost $O(nm^2)$ of membership checking. The \#NFA trajectory suggests that the exponents of the first FPRAS are an artifact of the analysis rather than intrinsic to the problem. We show that the same is true for \#DNNF.

The primary contribution of this work is a significant step towards our goal of a practical FPRAS for \#DNNF, which is captured by the following theorem:

\begin{theorem}\label{thm:dnnf}
	There is an algorithm that takes as input a DNNF circuit $\varphi$ over $n$ variables, not necessarily smooth, together with $\varepsilon \in (0,1]$ and $\delta \in (0,1)$, and returns an estimate $\mathsf{est}$ such that $\Pr\left[ \mathsf{est} \in (1 \pm \varepsilon)|\mods(\varphi)|\right] \geq 1 - \delta$, and runs in time
	\begin{align*}
		O\big(n\,|\varphi|^3 \big(\varepsilon^{-2}\log |\varphi| + n\big) \log(1/\delta)\big).
	\end{align*}
\end{theorem}

Since approximate counting and almost-uniform sampling are inter-reducible for this self-reducible problem, an almost-uniform sampler for $\mods(\varphi)$ follows with the same complexity.

While we had originally set out to improve the runtime complexity, it is rather pleasing to arrive at an algorithm that is significantly easier and more intuitive to state, which, in our view, makes it accessible for teaching in an introductory graduate course.. 

The rest of the section is organized as follows: we introduce the necessary notations and preliminaries in Section~\ref{sec:intro-prelims}, and then survey the prior approach of Meel and de Colnet, wherein we identify the primary bottlenecks. We then discuss how our approach addresses each of these bottlenecks, and close out the section with a formal statement of our results.

\subsection{Notations and Definitions}\label{sec:intro-prelims}

We use the notations and definitions (verbatim, whenever possible) from~\cite{deColnetMeel24,GoreJKSM97}.  Let $\Delta = (\Omega,
I, O)$ be an algebra on the underlying set $\Omega$, with a distinguished
subset $I \subset \Omega$ of primitive elements (also referred to as
inputs/variables) and operators $O$. A $\Delta$ program is a sequence $\calP =
(q_i \in \Omega: 0 \leq i \leq |\calP|-1)$ ($|\calP|$ represents the size of
$\calP$) such that for all $0 \leq i \leq |\calP|-1$, either $q_i \in I$ or
$q_i = q_j \circ q_k$ where $i < j$ and $i < k$ and $\circ \in O$. We refer to
each $q_i$ as a node, and when $q_i = q_j \circ q_k$, we call $q_j$ and $q_k$
the children of $q_i$, denoted by the notation $\prev(q_i)$. The \emph{height}
of a node is its distance to an input node. Input nodes have height 0; if $q_i
= q_j \circ q_k$, then the height of $q_i$ is one plus the maximum of the
height of $q_j$ and $q_k$. The depth of $\calP$ is the maximum height of any
$q_i$. We say that $\calP$ computes $f \in \Omega$ if $f = q_{k}$ where $k =
|\calP|-1$ and $q_{k}$ is also referred to as the root node of $\calP$.

Our core technical analysis relies on $(+,\times)$ programs, which are defined
over the algebra $\Delta = ([X], X, $ $ \{+,\times\})$ where $X$ is a finite
set of variables and $[X]$ is the semiring of polynomials with integer
non-negative coefficients. Therefore, a $(+,\times)$ program $\calP$ computes a
(multivariate) polynomial with non-negative integer coefficients. We will refer
to every node of the program by the corresponding operation: input nodes have
no children and are labeled by variables, $\times$ nodes have two children and
are labeled by $\times$, and $+$ nodes have an unbounded number of children and
are labeled by $+$. The size $|\calP|$ of the $(+,\times)$ program $\calP$ is its number of nodes. The children of a node are ordered, so $\children(q)$ is
not a set but a sequence of nodes. We will assume a total ordering $\prec$ on
the nodes of the program and that for every node, the ordering of its children
is consistent with $\prec$.

The \emph{degree} of $q$, denoted as $\deg(q)$, is defined inductively: if $q$
is an input node, then $\deg(q) = 1$; if $q_i = q_j + q_k$, then $\deg(q_i) =
\max(\deg(q_j), \deg(q_k))$; and if $q_i = q_j \times q_k$, then $\deg(q_i) =
\deg(q_j) + \deg(q_k)$. The \emph{support} of $q$, denoted by $\supp(q)$, is the set of monomials of the
multilinear polynomial represented by $q$. By monomials, we really mean the
monomials stripped of their integer coefficient; for instance, $\supp(2xy +
3xz) = \{xy,xz\}$. We denote by $\var(q)$ the set of variables appearing below $q$, that is, labeling nodes
that are descendants of $q$.

\begin{figure}
	\centering
	\begin{tikzpicture}[yscale=1.85,xscale=0.70]
		\def\sep{1};
		\def\op{40};
		\def\dis{-5pt}
		\def\labelcolor{cyan}
		\node[label={[label distance=\dis]-90:\footnotesize{$\textcolor{\labelcolor}{q_{11}}$}}] (v) at (-1,0) {$x_1$};
		\node[label={[label distance=\dis]-90:\footnotesize{$\textcolor{\labelcolor}{q_{12}}$}}] (y) at (0,0) {$x_2$};
		\node[label={[label distance=\dis]-90:\footnotesize{$\textcolor{\labelcolor}{q_{13}}$}}] (x) at (1,0) {$x_3$};
		\node[label={[label distance=\dis]-90:\footnotesize{$\textcolor{\labelcolor}{q_{14}}$}}] (nx) at (2,0) {$x_4$};
		\node[label={[label distance=\dis]-90:\footnotesize{$\textcolor{\labelcolor}{q_{15}}$}}] (ny) at (3,0) {$x_5$};
		\node[label={[label distance=\dis]-90:\footnotesize{$\textcolor{\labelcolor}{q_{16}}$}}] (nz) at (4,0) {$x_6$};
		\node[label={[label distance=\dis]-90:\footnotesize{$\textcolor{\labelcolor}{q_{17}}$}}] (nw) at (5,0) {$x_7$};
		\node[label={[label distance=\dis]-90:\footnotesize{$\textcolor{\labelcolor}{q_{18}}$}}] (w) at (6,0) {$x_8$};
		\node[label={[label distance=\dis]-90:\footnotesize{$\textcolor{\labelcolor}{q_{19}}$}}] (z) at (7,0) {$x_9$};

		\node[label={[label distance=\dis]180:\footnotesize{$\textcolor{\labelcolor}{q_7}$}}] (o0) at (-0.5,0.5) {$+$};
		\node[label={[label distance=\dis]180:\footnotesize{$\textcolor{\labelcolor}{q_8}$}}] (o1) at (1.5,0.5) {$+$};

		\node[label={[label distance=\dis]180:\footnotesize{$\textcolor{\labelcolor}{q_4}$}}] (a1) at (0,1) {$\times$};
		\node[label={[label distance=\dis]180:\footnotesize{$\textcolor{\labelcolor}{q_5}$}}] (a2) at (2,1) {$\times$};
		\node[label={[label distance=\dis]180:\footnotesize{$\textcolor{\labelcolor}{q_9}$}}] (a4) at (4.5,0.5) {$\times$};
		\node[label={[label distance=\dis]180:\footnotesize{$\textcolor{\labelcolor}{q_{10}}$}}] (a5) at (6.5,0.5) {$\times$};

		\node[label={[label distance=\dis]180:\footnotesize{$\textcolor{\labelcolor}{q_3}$}}] (o2) at (0.5,1.5) {$+$};
		\node[label={[label distance=\dis]180:\footnotesize{$\textcolor{\labelcolor}{q_6}$}}] (o3) at (5.55,1) {$+$};

		\node[label={[label distance=\dis]180:\footnotesize{$\textcolor{\labelcolor}{q_1}$}}] (a6) at (1,2) {$\times$};
		\node[label={[label distance=\dis]180:\footnotesize{$\textcolor{\labelcolor}{q_2}$}}] (a7) at (5.5,2) {$\times$};

		\node[label={[label distance=\dis]180:\footnotesize{$\textcolor{\labelcolor}{q_0}$}}]  (o4) at (3.5,2.5) {$+$};

		\node (f) at (-1,2.9) {$ $};

		\draw (x) -- (o1) -- (nx);
		\draw (x) -- (a1) -- (o0);
		\draw (v) -- (o0);
		\draw (a1) -- (o0) -- (y);
		\draw (o1) -- (a2) -- (ny);
		\draw (nz) -- (a4) -- (nw);
		\draw (z) -- (a5) -- (w);
		\draw (a4) -- (o3) -- (a5);
		\draw (a1) -- (o2) -- (a2);
		\draw (a2) -- (a7) -- (a5);
		\draw (o2) -- (a6) -- (o3);
		\draw (a6) -- (o4) -- (a7);

	\end{tikzpicture}
	\caption{A $(+,\times)$ program}\label{figure:running_example}
\end{figure}
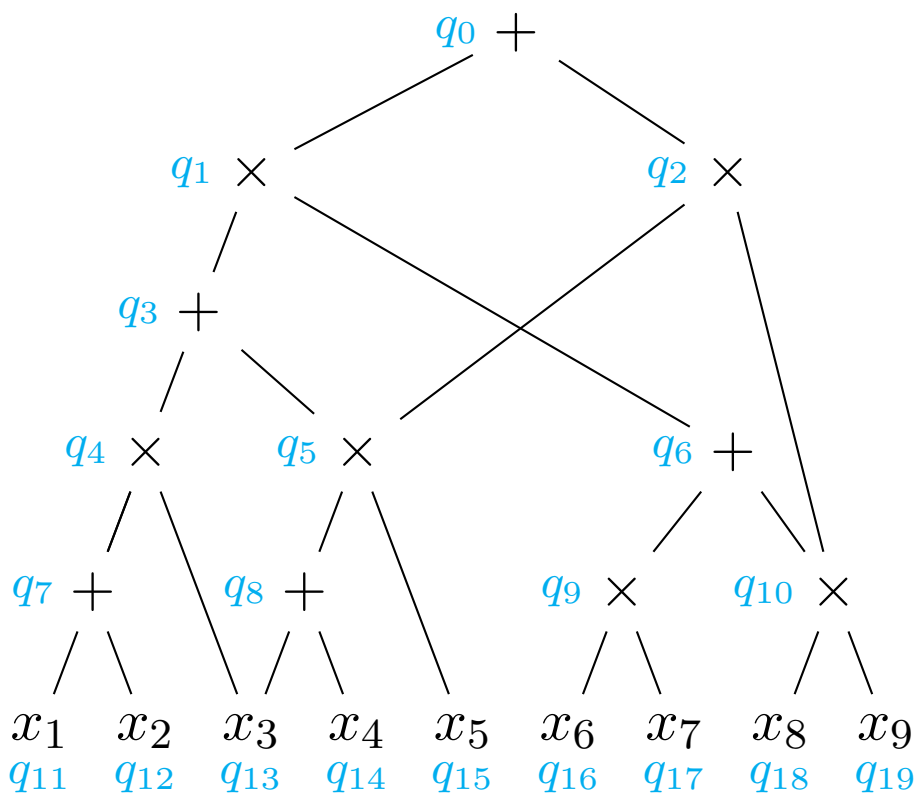

The program is \emph{homogeneous} when every $+$ node $q_i = q_j + q_k$ satisfies $\deg(q_j) = \deg(q_k)$. The program is \emph{multilinear} when each node computes a multilinear polynomial. Figure~\ref{figure:running_example} represents a multilinear homogeneous $(+,\times)$ program and will be used as a running example; we shall assume the node ordering $q_0 \prec q_1 \prec q_2 \prec \dots 	\prec q_{19}$.
\begin{proposition}\label{fact:product_are_decomposable}
	Every $\times$ node $q = q_1 \times q_2$ in a multilinear $(+,\times)$ program is such that $\var(q_1) \cap \var(q_2) = \emptyset$ and $\supp(q) = \supp(q_1) \otimes \supp(q_2)$, where $\otimes$ is the cross product. In particular, every $\alpha \in \supp(q)$ factors uniquely as $\alpha = \alpha_1\alpha_2$ with $\alpha_1 \in \supp(q_1)$ and $\alpha_2 \in \supp(q_2)$.
\end{proposition}
\leanref[split: var-disjointness is the \texttt{tms} clause of \texttt{Circuit.WF}, the cross product the \texttt{tms} clause of \texttt{Circuit.models}, and the unique factorization the injectivity inside \texttt{card\_tms}]{Circuit.card\_tms}{ApproxDNNF/Algorithm/CoinModel/DNNFCircuit.lean}

While the standard definitions of $\Delta$ programs restrict the {\em fan-in}
of $+$ nodes to two, we will work with relaxations of $(+,\times)$ programs
wherein the $+$ nodes can have unbounded children, and the $\times$
nodes have a fan-in of two. Accordingly, we assume throughout that no $+$ node
has another $+$ node as a child; this normalization is without loss of
generality, as adjacent $+$ nodes can be flattened without affecting the
support or increasing the program size. Note that the number of edges in $\calP$ is $O(|\calP|^2)$.

Figure~\ref{figure:running_example} shows the multilinear homogeneous $(+,\times)$ program used as a running example in the paper.

\subsection{Overview of Approach of Meel and de Colnet}

The high-level idea of Meel and de Colnet's approach is conceptually simple. Let $n = \deg(\calP)$. The nodes of $\calP$ are visited in bottom-up order, and for every node $q$, we compute or construct the following objects:

\begin{itemize}
	\item A rational number $p(q)$ that estimates $\frac{16n}{|\supp(q)|}$. 
	\item Sets of samples $S^1(q), \dots, S^{\nSamples}(q)$, where $\nSamples$ is fixed. The number $\nSamples$ of sample sets per node is a product $\nSamples = n_s \cdot n_t$, with $n_s$ and $n_t$ polynomial in the input size (see Section~\ref{sec:algorithm} for exact values). Each $S^r(q)$ is a subset of $\supp(q)$. Ideally, the $\nSamples$ sets would be stochastically independent, but that is not the case here for technical reasons. While the number $\nSamples$ of sample sets per node is predefined, the size of each sample set is not. One of the main challenges is to keep these sets small to ensure polynomial running time.
\end{itemize}

Nodes of $\calP$ with effective height $0$ (roughly, those with $|\supp(q)| \leq 16n|\calP|^2$; see Section~\ref{sec:definitions} for the formal definition) have a small $\supp(q)$, and, therefore, for these nodes, the algorithm finds $\supp(q)$, sets $p(q)$ to its target value (i.e., $\frac{16n}{|\supp(q)|}$), and independently constructs the sets $\{ S^r(q) \}_{r=1}^{\nSamples}$
by sampling directly from $\supp(q)$. For nodes of higher effective height, $p(q)$ and $S^r(q)$ are computed in a randomized procedure that uses the values of $p(\cdot)$ and $S^r(\cdot)$ already obtained for the children of $q$. In particular, the samples for $q$ are constructed directly from its children's samples. Once all nodes of $\calP$ have been processed, the algorithm outputs $\frac{16n}{p(o)}$, where $o$ is the output node of $\calP$. Informally, if $p(o)$ is a good estimate of $\frac{16n}{|\supp(o)|}$, then the algorithm outputs a good estimate of $|\supp(o)|$, which equals $|\supp(\calP)|$.

A core insight of their approach  is to abandon the desire for independence altogether. Of course, we then need to quantify the dependence. Before discussing how $p(q)$ and $S^r(q)$ are computed, we introduce the procedure $\reduce$ that takes a set $\mathcal{Z}$ and a probability $t$ and returns a copy of $\mathcal{Z}$ in which every element is kept with probability $t$.

\begin{algorithm}[H]
	\begin{algorithmic}[1]
		\STATE $\mathcal{Z'} \leftarrow \emptyset$
		\FOR{$z \in \mathcal{Z}$}
		\STATE add $z$ to $\mathcal{Z'}$ with probability $t$
		\ENDFOR
		\STATE return $\mathcal{Z'}$
	\end{algorithmic}
	\caption{$\reduce(\mathcal{Z},t)$}
\end{algorithm}

\noindent

We assume $q$ has effective height at least $1$ and that the values $p(\cdot)$ and $S^r(\cdot)$ are known for its children. The computation differs depending on the type of $q$:
\begin{enumerate}
	\item[•] If $q$ is a $\times$ node $q = q_1 \times q_2$ then
	\begin{align*}
		\hat{S}^{r}(q) &= S^{r}(q_1) \otimes S^{r}(q_2)		\quad\qquad
		p(q) = \frac{p(q_1) p(q_2)}{16n} 			\\			
		\quad\qquad
		S^{r}(q) &= \reduce\left( \hat{S}^{r}(q) , \frac{p(q)}{p(q_1) p(q_2)}\right)
	\end{align*}
	where $\otimes$ denotes  the cross product over the sets, and $r$ ranges in $[\nSamples]$.
	
	\item[•] If $q$ is a $+$ node $q = q_1 + q_2$ (assuming fan-in two for simplicity) with $q_1 \prec q_2$. The technical difficulty for $+$ nodes arises from the fact that it is possible that for a given $\alpha \in \supp(q)$, we have  $\alpha \in \supp(q_1)$ as well as $\alpha \in \supp(q_2)$. Therefore, in order to ensure no $\alpha$ has undue advantage even if it lies in the support of multiple children, we compute $S^r(q)$ as follows: 
	\begin{align*}
		\rho &= \min(p(q_1),p(q_2)) \\
		\hat{S}^r(q) &= \reduce\left(S^r(q_1), \frac{\rho}{p(q_1)}\right) \cup \left(\reduce\left(S^r(q_2), \frac{\rho}{p(q_2)}\right) \setminus \supp(q_1)\right)  \\
		p(q) &= 16n\rho  \cdot \left(\underset{0 \leq j < n_t}{\median}\frac{1}{n_s}\sum\limits_{r = j\cdot n_s+1}^{(j+1)n_s}|\hat{S}^r(q)|\right)^{-1} \\
		S^r(q) &= \reduce\left(\hat{S}^r(q), \frac{p(q)}{\rho}\right)
	\end{align*} 
	where $r$ ranges in $[\nSamples]$.
\end{enumerate}

There are a few things to unpack here. First, in both cases, the sets $S^r(q)$ are reduced from intermediate sets $\hat{S}^r(q)$ in such a way that 
\begin{equation}\label{equation:uniform}
	\Pr[\alpha \in S^r(q)] = p(q)
\end{equation}
holds for every $\alpha$ in $\supp(q)$. Because the sets $S^r(q)$ must remain small for polynomial running time, $p(q)$ is computed to be in the interval $\frac{16n(1 \pm \kappa)}{|\supp(q)|}$ with high probability, where $\kappa$ is a fixed parameter (which, as we will see below, has to be polynomially small in $n$), so that the expected size of $S^r(q)$ is linear in $n$, as $\mathbb{E}|S^r(q)| = p(q)|\supp(q)|$. We call this interval $\Delta(q)$.

Let us now turn to the $+$ node $q = q_1 + q_2$. The usage of $S^r(q_2) \setminus \supp(q_1)$ ensures that for every $\alpha \in \supp(q)$, there is exactly one child $q'$ of $q$ such that, if $\alpha \in \hat{S}^r(q)$, then $\alpha \in S^r(q')$, and therefore, no $\alpha$ has {\em undue advantage}. 
Now, moving to $\times$ nodes, things are simpler here, as the guarantee that $p(q) \in \Delta(q)$ propagates from the children to $q$ by construction, albeit with a deterioration in the quality of the guarantee, as we discuss next.

Let us now focus on the primary Achilles' heel of Meel and de Colnet's approach: depth reduction. The reason we need to perform depth reduction is, incidentally, due to what seemed to be the least troublesome of all the steps: the $\times$ node. Consider $q = q_1 \times q_2$. If $p(q_i) \in (1 \pm \eta) \frac{16n}{|\supp(q_i)|}$ for $q_i \in \{q_1, q_2\}$, then by construction $p(q) = \frac{p(q_1)p(q_2)}{16n} \in (1 \pm \eta)^2 \frac{16n}{|\supp(q)|}$. That is, the error at a $\times$ node is not re-centered but is inherited from its children and compounds: if the errors at the leaves are $e^{\pm\kappa}$, then the error at a node of effective height $i$ can be as large as $e^{\pm\kappa 2^i}$. To keep the error at the output node bounded by a constant, we must ensure that the depth of the $(+,\times)$ program is at most logarithmic in $n$ and, at the same time, take $\kappa = O(\varepsilon/n^3)$. The latter is not free either, as the number $n_s$ of samples that are averaged at a $+$ node scales as $\kappa^{-2}$, i.e., $n_s = \Theta(n^6\varepsilon^{-2})$, and this is where the large exponent of $n$ in the final runtime comes from. The logarithmic depth is achieved by a preprocessing step, namely the depth reduction of Valiant, Skyum, Berkowitz, and Rackoff~\cite{ValiantSBR83} (extended by~\cite{GoreJKSM97} to $+$ nodes of unbounded fan-in), which transforms $\calP$ into an equivalent program of depth at most $3\lceil \log_2 n \rceil$. There is, of course, no free lunch: depth reduction leads to a \emph{quadratic} increase in the size of the program, from $|\calP|$ to $O(|\calP|^2)$, and since the runtime of $O(n^{15}|\calP|^{14}\varepsilon^{-4}\log(1/\delta))$ holds for the program \emph{after} depth reduction, the bound in terms of the original program $\calP$ is $O(n^{15}|\calP|^{28}\varepsilon^{-4}\log(1/\delta))$, i.e., the blowup alone is responsible for a factor of $|\calP|^{14}$ in the final complexity. Furthermore, to bound the number of values $p(q)$ can take, the estimates must be rounded to a fixed set of acceptable values, and the analysis then requires a union bound over the exponentially many possible histories of these values.

We also highlight another critical bottleneck: the aforementioned technique requires the program to be homogeneous. Since we start with a DNNF circuit $\varphi$, this requires the DNNF to be smooth, which can be achieved with a blowup of $O(n|\varphi|)$ in size, so that $|\calP| = O(n|\varphi|)$. Recall that the final runtime is $O(n^{15}|\calP|^{14}\varepsilon^{-4}\log(1/\delta))$ on the depth-reduced program, and therefore, the blowup due to smoothing, together with that of depth reduction, propagates into every factor of the running time. Such polynomial blowups are usually not a concern when one is focused on the search for polynomial-time randomized schemes, but they become a significant obstacle when one is interested in a practical algorithm.

The third bottleneck is more subtle and has to do with the cost of the membership checks. Recall that for a $+$ node $q = q_1 + q_2$ with $q_1 \prec q_2$, the usage of $S^r(q_2) \setminus \supp(q_1)$ requires us to decide, for every monomial $\alpha$ sampled through $q_2$, whether $\alpha \in \supp(q_1)$. Meel and de Colnet observe that this is feasible in polynomial time: it amounts to evaluating, over the sub-program rooted at $q_1$, whether $\alpha$ can be derived. Their algorithm answers every such query from scratch, and it does not matter much, as the running time is dominated by the cost of materializing the cross products at $\times$ nodes. But there is no free lunch here either: once the cost of the cross products is out of the picture, which, as we will see, we can ensure, the membership checks become the dominant term. This is because the same monomials are asked about again and again: against several siblings, across all the repetitions of the estimator, and once more at every ancestor $+$ node that they reach.

\subsection{Technical Overview of Our Approach}

We now focus on addressing the three key bottlenecks: the reliance on depth reduction, the need for homogeneity, and the cost of the membership checks. We start with the first, which, as discussed above, originates in the $\times$ node.

It is perhaps worthwhile to remark that the approach of Meel and de Colnet does seem very natural. To see why, consider a set $Z$ that can be expressed as the cartesian product of two sets, i.e., $Z = A \times B$, and suppose we are interested in estimating $|Z|$. If we have estimates $\hat{a}$ and $\hat{b}$ for $|A|$ and $|B|$, respectively, it is rather natural to estimate $|Z|$ as $\hat{z} = \hat{a}\hat{b}$. Of course, if $\hat{a} \in (1\pm\eta)|A|$ and $\hat{b} \in (1\pm\eta)|B|$, then $\hat{z} \in (1\pm\eta)^2|Z|$, and so, in some sense, it looks like the quadratic blowup in the error at every $\times$ node is indeed unavoidable. From this perspective, a natural question is: what can we do to avoid this blowup? It turns out that there is a very simple idea that, somewhat surprisingly, works: if we have \emph{samples} of $A$ and $B$, and not just estimates of their sizes, then we can estimate $|Z|$ afresh instead of inheriting the errors of $\hat{a}$ and $\hat{b}$.

To see how, let $S_A$ be a subset of $A$ obtained by keeping every element of $A$ independently with probability $p_A$, and let $S_B$ be obtained similarly from $B$ with probability $p_B$. Consider the cross product $S_A \otimes S_B$. For every $(a,b) \in Z$, we have $\Pr[(a,b) \in S_A \otimes S_B] = p_Ap_B$, and therefore $\mathbb{E}\big[|S_A \otimes S_B|\big] = p_Ap_B|Z|$. In other words, $\frac{|S_A \otimes S_B|}{p_Ap_B}$ is an unbiased estimator of $|Z|$. It is worth emphasizing what has changed: the quality of this estimator does not depend on how well $p_A$ and $p_B$ approximate $\frac{1}{|A|}$ and $\frac{1}{|B|}$; $p_A$ and $p_B$ are the probabilities that were \emph{used} to construct the samples, and the estimator is unbiased no matter what they are. What they do influence is the variance: the relative variance of the estimator is roughly $\frac{1}{p_A|A|} + \frac{1}{p_B|B|}$, which is small as soon as each of $S_A$ and $S_B$ is expected to have sufficiently many elements; this is precisely the role of the factor $16n$ in the target $\frac{16n}{|\supp(q)|}$. We can then reduce the variance further, and boost the probability of success, using the standard median-of-means estimator over several independent copies of $(S_A,S_B)$. The result is a fresh $(1\pm\kappa)$-estimate of $|Z|$ whose error is \emph{re-centered}: it does not depend on the errors of the estimates of the children, and therefore, does not compound as we go up the program.

The same view also takes care of sampling. Since every $(a,b) \in Z$ appears in $S_A \otimes S_B$ with probability $p_Ap_B$, the cross product is itself a sample of $Z$, which is exactly what we need for the parent of $q$. The only issue is its size: if $S_A$ and $S_B$ each have about $16n$ elements, then $S_A \otimes S_B$ has about $(16n)^2$ elements, and sizes would square at every $\times$ node. We therefore thin the cross product using $\reduce$, keeping every element with probability $\frac{p}{p_Ap_B}$, so that the resulting set is a sample of $Z$ in which every element appears with probability $p$, where $p$ is our fresh estimate of $\frac{16n}{|Z|}$. 

Let us now relate this back to the program. Let $q = q_1 \times q_2$. By Proposition~\ref{fact:product_are_decomposable}, $\supp(q) = \supp(q_1) \otimes \supp(q_2)$, and therefore, $q$ is exactly the situation above with $A = \supp(q_1)$, $B = \supp(q_2)$, and $S_A, S_B$ being the sample sets $S^r(q_1), S^r(q_2)$ of the children. Our algorithm, therefore, computes $\widehat{S}^r(q) = S^r(q_1) \otimes S^r(q_2)$ and $\rho(q) = p(q_1)p(q_2)$, applies a median-of-means estimator to the quantities $\rho(q)^{-1}|\widehat{S}^r(q)|$ to obtain a fresh estimate $\hat\rho(q)$ of $\frac{16n}{|\supp(q)|}$, sets $p(q) = \min(\rho(q),\hat\rho(q))$ (so that $p(q)$ is a valid probability to re-sample with), and sets $S^r(q) = \reduce\big(\widehat{S}^r(q), \frac{p(q)}{\rho(q)}\big)$. Compare this with the corresponding step of Meel and de Colnet, wherein $p(q) = \frac{p(q_1)p(q_2)}{16n}$ is set deterministically: the only difference is that we use the product $p(q_1)p(q_2)$ as the probability with which the cross product was sampled, and not as an estimate of $\frac{16n}{|\supp(q)|}$ to be trusted blindly. The same step is performed at every node, $+$ and $\times$ alike, and therefore, neither depth reduction nor rounding of the estimates is needed, and the algorithm works on $\calP$ directly. The price we pay is in the analysis: the sets $S^r(q)$ at different nodes (and, to a lesser extent, for different values of $r$) are far from independent, and the estimate $p(q_i)$ of a child is itself a random variable that determines the distribution of the sets of its parent. Handling this dependence, via a coupling with a ``spirited'' version of the algorithm and a layered decomposition of the dependencies, is the technical heart of our analysis.

Having discussed the $\times$ node, let us now turn to the second bottleneck: homogeneity. Recall that the program we obtain from a DNNF circuit is homogeneous only if the circuit is smooth. For a non-smooth circuit, consider a $+$ node $q$ with a child $q_i$ that misses a set $D_i$ of variables. Every monomial of $\supp(q_i)$ then stands for $2^{|D_i|}$ models of $q$, one for every choice of literals for the missing variables. The standard way to restore homogeneity is smoothing, which splices a chain of $\Theta(|D_i|)$ gadget nodes onto every such edge, and thereby multiplies the size of the circuit by a factor of up to $n$. As we saw above, this blowup is not innocuous, since it propagates into every factor of the running time.

Turns out, there is no need to account for the missing variables explicitly. Instead of a chain of gadgets, we attach to the edge a single atomic leaf, which we call a \emph{block leaf}, that stands for all $2^{|D_i|}$ completions at once; the edge is reattached via a fresh $\times$ node $q_i \times b_{D_i}$. What makes this work is that, unlike any other node, everything about a block leaf is available in closed form: its support has exactly $2^{|D_i|}$ elements, and for every $p \in [0,1]$, we can draw a set in which each element is kept with probability $p$ without ever enumerating the $2^{|D_i|}$ elements. Therefore, from the perspective of the analysis, a block leaf is a node whose estimate is exact and whose samples are perfect, and so it neither adds to the failure probability nor disturbs the rest of the machinery. At the fresh $\times$ node, the samples of $q_i$ are combined with those of the block leaf exactly as at any other $\times$ node. Of course, if the circuit is smooth to begin with, no block leaf is introduced. We defer the formal definitions of block leaves and of the resulting extension of a program, together with the proof that its size is $O(|\varphi|)$, to Section~\ref{sec:extension}.

Let us now turn to the third bottleneck: the membership checks. Recall that for a $+$ node $q = q_1 + q_2$ with $q_1 \prec q_2$, no monomial should have an undue advantage, and therefore, for every monomial $\alpha$ sampled through $q_2$, we must decide whether $\alpha \in \supp(q_1)$. Answering a single such query amounts to evaluating, over the sub-program rooted at $q_1$, whether $\alpha$ can be derived, which takes time $O(|\calP|)$ in the worst case. Such queries are asked for every monomial in every sample set, against every earlier sibling, and again at every ancestor $+$ node that the monomial reaches. Altogether, this is what dominates the running time: a monomial triggers $O(|\calP|)$ queries, and if each of them is answered afresh at a cost of $O(|\calP|)$, the cost of the union steps is $O(\theta|\calP|^3)$, where $\theta$ bounds the total size of the sample sets.

The natural response is to cache the answers. The catch is what to index the cache with. A node $\hat{q}$ is defined only over its own variables $\var(\hat{q})$, which are typically a strict subset of the variables of the monomials floating around in the program. So, asking whether a monomial $\alpha$ lies in $\supp(\hat{q})$ is the wrong question: the answer is trivially negative as soon as $\alpha$ mentions a variable outside $\var(\hat{q})$, and it is not reusable. The right object is the \emph{projection} of $\alpha$ onto $\var(\hat{q})$, and we index the cache by pairs of a node and a projection. It is worth emphasizing that this is what makes caching pay off, and not merely what makes it well defined: since monomials in a multilinear program are glued together from a comparatively small pool of sub-monomials, different sampled monomials very often agree on $\var(\hat{q})$, and they then share the same entry. Every (node, projection) pair is computed at most once during the entire run, and so the union steps cost $O(\theta|\calP|^2)$ in total instead of $O(\theta|\calP|^3)$. The entries are computed bottom-up: the entry at a $\times$ node is a join of the entries of its children, which range over disjoint sets of variables, and the entry at a $+$ node is a union over the entries of its children. The details of the cache and the analysis of its cost are in Section~\ref{sec:caching}.

\subsection{Our Results}

We close out this section by stating our key technical result formally. As discussed above, the algorithm works not just with $(+,\times)$ programs but with their \emph{extended} counterparts, that is, programs that may contain block leaves; ordinary programs are, of course, the special case with no block leaf.

\begin{restatable}{theorem}{mainResult}\label{thm:main}
	There is an algorithm that takes as input a multilinear and homogeneous $(+,\times)$ program $\calP$ of degree $n$, possibly with block leaves, together with $\varepsilon \in (0,1]$ and $\delta \in (0,1)$, and returns an estimate $\mathsf{est}$ such that $\Pr\left[ \mathsf{est} \in (1 \pm \varepsilon)|\supp(\calP)|\right] \geq 1 - \delta$, and runs in time
	\[
	O\big(n\,|\calP|^3 (\varepsilon^{-2}\log|\calP| + n) \log(1/\delta)\big).
	\]
\end{restatable}

Let us now see how Theorem~\ref{thm:main} implies Theorem~\ref{thm:dnnf}. Recall that this is where we avoid smoothing: instead of smoothing $\varphi$, which would blow up its size by a factor of up to $n$, we complete every edge that misses variables with a single block leaf.

\begin{proof}[Proof of Theorem~\ref{thm:dnnf}]
Let $\varphi$ be a DNNF circuit over $n$ variables, not necessarily smooth. Since the $\vee$ and $\wedge$ nodes of $\varphi$ are binary, $\varphi$ has $E \leq 2|\varphi|$ edges. We first construct the syntactic program $\calP_\varphi$, normalize its $+$ nodes so that no $+$ node has a $+$ node as a child, and then build its extension $\calP := \widetilde{\calP_\varphi}$ (Definition~\ref{def:extension}). By Lemma~\ref{lemma:extension}, this takes time $O(n(|\varphi| + E)) = O(n|\varphi|)$ and yields a multilinear and homogeneous $(+,\times)$ program with block leaves, of degree $n$, such that $|\calP| = O(|\varphi|)$ and $|\supp(\calP)| = |\mods(\varphi)|$. Note that, crucially, the size is $O(|\varphi|)$ and not $O(n|\varphi|)$, which is what we would have obtained by smoothing. We now run the algorithm of Theorem~\ref{thm:main} on $\calP$ with the same $\varepsilon$ and $\delta$. Since $|\supp(\calP)| = |\mods(\varphi)|$, it returns an estimate $\mathsf{est} \in (1 \pm \varepsilon)|\mods(\varphi)|$ with probability at least $1 - \delta$, in time
\begin{align*}
&O\big(n\,|\calP|^3(\varepsilon^{-2}\log|\calP| + n)\log(1/\delta)\big) \\
&\quad= O\big(n\,|\varphi|^3(\varepsilon^{-2}\log|\varphi| + n)\log(1/\delta)\big),
\end{align*}
which dominates the $O(n|\varphi|)$ cost of constructing $\calP$.
\end{proof}

It is worth emphasizing that the bound we obtain is exactly what Theorem~\ref{thm:main} would give if the input circuit were already smooth: the non-smoothness of the input costs us nothing.

The rest of the paper is devoted to the formal proof of Theorem~\ref{thm:main}.

\section{Preliminaries}\label{sec:definitions}

In this section, we introduce the additional notations and preliminaries needed for the algorithm and its analysis, on top of those of Section~\ref{sec:intro-prelims}. We start with the notation that we use for approximations and for DNNF circuits, and then formalize the block leaves and the extended programs that were discussed in Section~\ref{sec:introduction}.
Given an integer $k$, $[k]$ denotes the set $\{1,2,\dots,k\}$. For $a$, $b$ and $\varepsilon < 1$
non-negative reals, $a \in (1 \pm \varepsilon)b$ denotes $(1 - \varepsilon)b
	\leq a \leq (1 + \varepsilon)b$ and $a \in (1 \pm \varepsilon)^{-1}b$ denotes
$b/(1 + \varepsilon) \leq a \leq b/(1 - \varepsilon)$. 

\subsection{DNNF Circuits}

We now turn our attention to DNNF circuits, which are refinements of circuits
in Negation Normal Form (NNF). Given a set of Boolean variables $X = \{x_1,
	x_2, \ldots, x_n\}$, let $\hat{X}$ be the set of literals (variables and their
negations) of $X$, i.e., $\hat{X} = \{x_1, \neg x_1, x_2, \neg x_2, \ldots,
	x_n, \neg x_n\}$. An NNF circuit can be viewed as a $(\vee,\wedge)$ program
defined over the algebra $(2^{\hat{X}}, \hat{X}, (\vee,\wedge))$. We use $\var(q)$ as defined in Section~\ref{sec:intro-prelims}, with $\var(x_i) = \var(\neg x_i) = \{x_i\}$ for literal nodes. An NNF circuit is
\emph{decomposable} (DNNF) if it holds that for every $\wedge$ node $q_i = q_j
	\wedge q_k$, we have $\var(q_j) \cap \var(q_k) = \emptyset$. 
	
	The counting problem \#DNNF is \#P-complete. Because of that, in practice one generally tries to construct DNNF circuits with specific properties, such as d-DNNF~\cite{DarwicheM02}, that make \#DNNF tractable ~\cite{Darwiche02,LagniezM17,KieselE23}, but on the downside, these properties often result in an exponential size increase~\cite{BovaCMS16}. 

A DNNF circuit is
\emph{smooth} if it holds that for every $\vee$ node $q_i = q_j \vee q_k$, we
have $\var(q_j) = \var(q_k)$. Every DNNF circuit $\varphi$ over $n$ variables
can be transformed, in time $O(n|\varphi|)$, into a smooth DNNF circuit of size
$O(n|\varphi|)$ computing the same function~\cite{DarwicheM02,ShihBBA19}. In contrast
with~\cite{deColnetMeel24}, we do \emph{not} assume that the input circuit is
smooth, and our algorithm never performs this transformation.

\subsection{Block Leaves and Extended Programs}\label{sec:extension}

We now formalize the machinery that allows our algorithm to consume non-smooth DNNF circuits directly, with no smoothing preprocessing. Throughout, we work with a set of $n$ \emph{blocks} $X =
	\{x_1,\dots,x_n\}$; with each block $x$ we associate the two program variables
$x$ and $\bar x$, which encode the two literals of the Boolean variable $x$.
For a node $q$, we denote by $\blocks(q)$ the set of blocks whose variables
appear below $q$; computing $\blocks(q)$ for every node is a single bottom-up
pass, in time $O(n|\calP|)$ with bitsets.

We extend the syntax of $(+,\times)$ programs with \emph{block leaves}: a block
leaf $b_D$, labeled by a nonempty set $D$ of blocks, is an input node computing
the polynomial $\prod_{x \in D}(x + \bar x)$. Therefore, $\supp(b_D)$ consists
of the $2^{|D|}$ monomials selecting exactly one variable per block of $D$, and
we set $\deg(b_D) = |D|$. Recall that a block leaf is \emph{exactly sampleable}, i.e.,
$|\supp(b_D)| = 2^{|D|}$ is known exactly, and for any $0 \leq p \leq 1$ the
random set $\reduce(\supp(b_D),p)$ can be drawn in expected time
$O\big(|D|\cdot(p\,2^{|D|}+1)\big)$ (draw its size from
$\mathrm{Binomial}(2^{|D|},p)$, then draw that many distinct selections
uniformly at random), without ever enumerating $\supp(b_D)$. The notions of
multilinearity and homogeneity, as well as
Proposition~\ref{fact:product_are_decomposable}, extend verbatim to programs
with block leaves.

Given a DNNF circuit $\varphi$ over the Boolean variables $X$, the
\emph{syntactic program} $\calP_\varphi$ is obtained by replacing every $\vee$
node with a $+$ node, every $\wedge$ node with a $\times$ node, and the
literals $x$ and $\lnot x$ with the program variables $x$ and $\bar x$; $+$
nodes are then normalized so that no $+$ node has a $+$ node as a child. Decomposability makes $\calP_\varphi$ multilinear, but
$\calP_\varphi$ is homogeneous only when $\varphi$ is smooth: at a $+$ node $q$
with a child $q_i$, the blocks of $D_i := \blocks(q) \setminus \blocks(q_i)$
are missing, and every monomial of $\supp(q_i)$ stands for $2^{|D_i|}$ models
of $q$, one per choice of literal for each missing block. As discussed in Section~\ref{sec:introduction}, rather than smoothing $\varphi$, we restore homogeneity at the program level, at a cost of $O(1)$ nodes per edge. Formally:

\begin{definition}[Extension]\label{def:extension}
	Let $\calP$ be a multilinear $(+,\times)$ program whose nodes are labeled by their block sets. The \emph{extension} $\extP$ of $\calP$ is obtained by replacing, for every $+$ node $q$ and every child $q_i$ with $D_i := \blocks(q)\setminus\blocks(q_i) \neq \emptyset$, the edge $(q,q_i)$ by the edge $(q,c_i)$, where $c_i := q_i \times b_{D_i}$ is a fresh $\times$ node and $b_{D_i}$ a fresh block leaf. If $\blocks(o) \subsetneq X$ for the root $o$, the root is likewise replaced by $o \times b_{X \setminus \blocks(o)}$.
\end{definition}
\leanref[\texttt{extend} recurses over the circuit completing each $+$-child with one block leaf; \texttt{completeTo}/\texttt{extendRoot} are the edge and root gadgets]{Circuit.extend}{ApproxDNNF/Smoothing/Extension.lean}

\begin{lemma}\label{lemma:extension}
	Let $\varphi$ be a DNNF circuit over $n$ variables, with $E$ edges, and let $\calP_\varphi$ be its syntactic program. Then $\widetilde{\calP_\varphi}$ is a multilinear and homogeneous $(+,\times)$ program with block leaves, of degree $n$ and size $|\widetilde{\calP_\varphi}| = O(|\varphi| + E)$, computable in time $O(n(|\varphi|+E))$, and $|\supp(\widetilde{\calP_\varphi})| = |\mods(\varphi)|$.
\end{lemma}
\leanref[the semantic half is formalized: \texttt{extend\_WF} gives multilinear+homogeneous (smooth, decomposable), and \texttt{dnnfModelCount\_extend}/\texttt{\_extendRoot} give $|\supp(\extP)| = |\mods(\varphi)|$. The size and $O(n(|\varphi|+E))$ running-time bounds are not formalized (no cost model)]{Circuit.extend\_models}{ApproxDNNF/Smoothing/Extension.lean}
\begin{proof}[Proof of Lemma~\ref{lemma:extension}]
	Multilinearity is preserved because the variables of the block leaf $b_{D_i}$ are exactly those of the blocks missing below $q_i$, hence disjoint from $\var(q_i)$. For homogeneity, an induction gives $\deg(q) = |\blocks(q)|$ for every node: this is immediate at input nodes and block leaves, at $\times$ nodes it follows from decomposability, and at a $+$ node $q$ each modified child satisfies $\deg(c_i) = \deg(q_i) + |D_i| = |\blocks(q)|$. Each edge of $\calP_\varphi$ gives rise to at most two fresh nodes, so $|\widetilde{\calP_\varphi}| \leq |\calP_\varphi| + 2E + 2$; the block labels cost $O(n(|\varphi|+E))$ to compute and each fresh node costs $O(n)$. Finally, a second induction shows that, for every original node $q$, the monomials of $\supp_{\extP}(q)$ select exactly one variable per block of $\blocks(q)$ and are in bijection with the satisfying assignments of the DNNF node $q$ over $\var(q)$: at a $+$ node, the cross product with $\supp(b_{D_i})$ ranges precisely over the assignments of the missing variables. The completion at the root accounts for the Boolean variables of $X$ that do not appear in $\varphi$, whence $|\supp(\widetilde{\calP_\varphi})| = |\mods(\varphi)|$.
\end{proof}

For an original node $q$, we refer to $|\supp_{\extP}(q)|$ as the
\emph{completed support size} of $q$: it counts the models of the DNNF node $q$
over $\var(q)$, rather than its syntactic monomials, and the two coincide
exactly when $\varphi$ is smooth (in which case $\widetilde{\calP_\varphi} =
	\calP_\varphi$). From Section~\ref{sec:algorithm} onward, the input to the
algorithm is a multilinear and homogeneous $(+,\times)$ program with block
leaves, of which ordinary multilinear homogeneous programs
(Theorem~\ref{thm:main}) are the special case with no block leaf, and
extensions $\widetilde{\calP_\varphi}$ of syntactic DNNF programs
(Theorem~\ref{thm:dnnf}) are the case of interest.

For the convenience of our analysis, we want to focus only on the nodes at
which the algorithm's estimates carry statistical error, and therefore, we use
the notion of {\em effective height}, adapted from~\cite{deColnetMeel24}. We
say that the effective height $\eh(q)$ of all nodes $q$ such that $|\supp(q)| \leq
	16n|\calP|^2$ is zero, and so is the effective height of every block leaf, of
whatever support size: what matters for the analysis is that at these nodes the
estimate $p(q)$ is exact and the sample sets are proper Bernoulli samples of
the support, which holds for small supports by enumeration and for block leaves
by exact sampleability. Furthermore, the effective height $\eh(q)$ of every other node $q$
is one plus the maximum of the effective height of its children. We denote by
$Q^i$ (resp. $Q^{\leq i}$, resp. $Q^{> i}$) the set of nodes of $\calP$ of
effective height $i$ (resp. $\leq i$, resp. $> i$). For obvious reasons, the
running example of Figure~\ref{figure:running_example} is small and has only nodes
of effective height $0$.

We also single out the set
\[
	V := \{q \in \calP : |\supp(q)| > 16n\},
\]
the set of nodes at which the algorithm of Section~\ref{sec:algorithm} uses
randomness. Since the support size never decreases from a node to its parent,
the complement of $V$ is closed under taking descendants.

\section{Derivation and Sampling Trees}\label{sec:derivation}

\subsection{Derivation Trees}

The combinatorial backbone of our analysis --- \emph{derivation trees}, the \emph{last common subtree nodeset}, and the antichain bound of Lemma~\ref{lemma:antichain_lemma} --- is due to the prior work of de Colnet and Meel \cite{deColnetMeel24}, where these notions were introduced for the very same class of programs. We recall them here, as preliminaries.

\begin{definition}
Let $q$ be a node in a $(+,\times)$ program and let $\alpha \in \supp(q)$. We associate the pair $(\alpha,q)$ with a unique \emph{derivation tree} rooted at $q$ and denoted by $\tree(\alpha,q)$.
\begin{itemize}
	\item If $q$ is an input node, then $\tree(\alpha,q) = q$. 
	\item If $q$ is a $+$ node, let $q'$ be the first child of $q$ such that $\alpha \in \supp(q')$. Then, $\tree(\alpha,q) = (q, \{\tree(\alpha,q')\})$
	\item If $q$ is a $\times$ node $q_1 \times q_2$ then we have  $\alpha = \alpha_1\alpha_2 $ such that $\alpha_1 \in \supp(q_1)$ and $\alpha_2 \in \supp(q_2)$. Then, $\tree(\alpha,q) = (q,\{\tree(\alpha_1,q_1), \tree(\alpha_2,q_2)\})$
\end{itemize}
\end{definition}

\begin{lemma}[{\cite{deColnetMeel24}}]\label{lemma:3n_nodes_max}
Let $\calP$ be a degree-$n$ multilinear $(+,\times)$ program, possibly with block leaves, where no $+$ node has a $+$ node child. Every derivation tree for $q \in \calP$ and $\alpha \in \supp(q)$ contains at most $4n$ nodes, including at most $n$ leaves and at most $3n$ internal ($+$ and $\times$) nodes.
\end{lemma}
\leanref[the $\leq n$-leaves half is the \texttt{DnnfWF.deg} hypothesis; the corrected total bound is \texttt{nodeCount\_le\_4n}, which the full-antichain second-moment count consumes over the whole $4n$-node universe --- block leaves included --- via \texttt{dallvisit\_card\_le\_4n}]{DerivTree.nodeCount\_le\_4n}{ApproxDNNF/Analysis/SecondMoment/DerivTree.lean}

Given two monomials $\alpha \in \supp(q)$ and $\alpha' \in \supp(q')$, for any nodes $q$ and $q'$, we call the \emph{last common subtree nodeset} of $\tree(\alpha,q)$ and $\tree(\alpha',q')$, denoted by $\lcsn(\tree(\alpha,q),\tree(\alpha',q'))$, the set of highest nodes such that $\hat{q} \in \lcsn(\tree(\alpha,q),\tree(\alpha',q'))$ if the following conditions hold true: 
\begin{itemize}
	\item $\hat{q}$ is a node in $\tree(\alpha,q)$ and the subtrees rooted at $\hat q$ in $\tree(\alpha,q)$ and $\tree(\alpha',q')$ are equal.
	\item There is no other tree containing node $\hat{q}$ that is a subtree of both $\tree(\alpha,q)$ and $\tree(\alpha',q')$. 
\end{itemize}

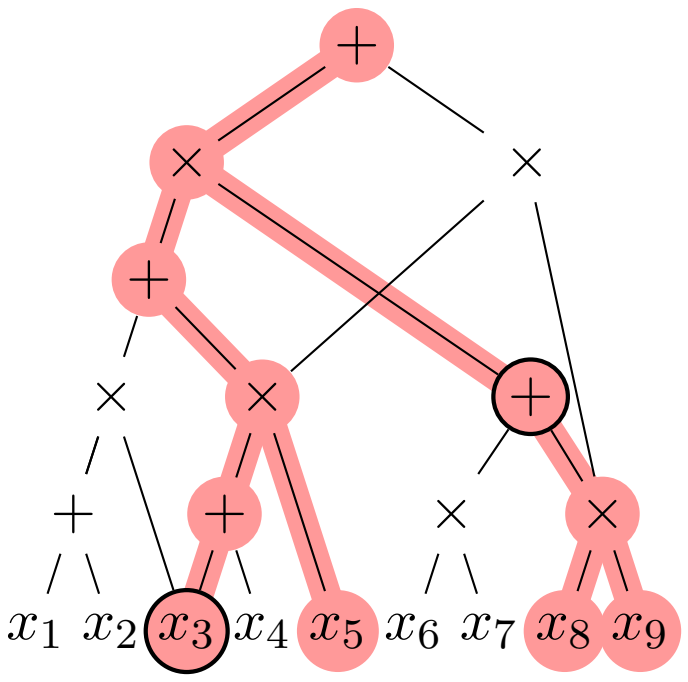
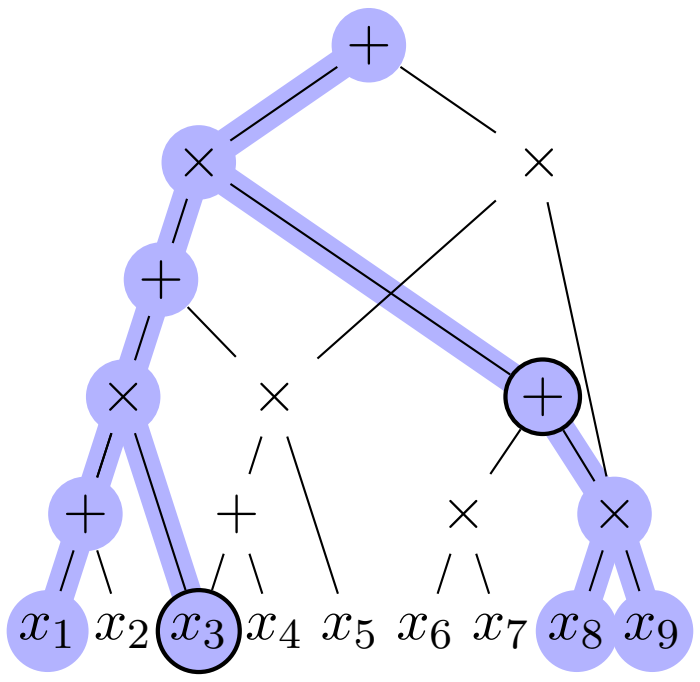
\begin{figure}
	\centering
	\begin{subfigure}{0.48\textwidth}
		\centering
		\begin{tikzpicture}[yscale=1.55,xscale=0.5]
			\def\sep{1};
			\def\op{40};
			\def\treecolor{red};

			\draw[\treecolor!\op,line width=0.2cm] (1.5,0.5) -- (2,1);
			\draw[\treecolor!\op,line width=0.2cm] (1,0) -- (1.5,0.5);
			\draw[\treecolor!\op,line width=0.2cm] (2,1) -- (3,0);
			\draw[\treecolor!\op,line width=0.2cm] (6.5,0.5) -- (6,0);
			\draw[\treecolor!\op,line width=0.2cm] (7,0) -- (6.5,0.5);
			\draw[\treecolor!\op,line width=0.2cm] (5.5,1) -- (6.5,0.5) ;
			\draw[\treecolor!\op,line width=0.2cm] (0.5,1.5) -- (2,1);
			\draw[\treecolor!\op,line width=0.2cm] (0.5,1.5) -- (1,2);
			\draw[\treecolor!\op,line width=0.2cm] (1,2) -- (5.5,1);
			\draw[\treecolor!\op,line width=0.2cm] (1,2) -- (3.25,2.5);

			\node (v) at (-1,0) {$x_1$};
			\node (y) at (0,0) {$x_2$};
			\node[fill=\treecolor!\op,circle,inner sep=\sep,draw,thick] (x) at (1,0) {$x_3$};
			\node (nx) at (2,0) {$x_4$};
			\node[fill=\treecolor!\op,circle,inner sep=\sep] (ny) at (3,0) {$x_5$};
			\node (nz) at (4,0) {$x_6$};
			\node (nw) at (5,0) {$x_7$};
			\node[fill=\treecolor!\op,circle,inner sep=\sep] (w) at (6,0) {$x_8$};
			\node[fill=\treecolor!\op,circle,inner sep=\sep] (z) at (7,0) {$x_9$};

			\node (o0) at (-0.5,0.5) {$+$};
			\node[fill=\treecolor!\op,circle,inner sep=\sep] (o1) at (1.5,0.5) {$+$};

			\node (a1) at (0,1) {$\times$};
			\node[fill=\treecolor!\op,circle,inner sep=\sep] (a2) at (2,1) {$\times$};
			\node (a4) at (4.5,0.5) {$\times$};
			\node[fill=\treecolor!\op,circle,inner sep=\sep] (a5) at (6.5,0.5) {$\times$};

			\node[fill=\treecolor!\op,circle,inner sep=\sep] (o2) at (0.5,1.5) {$+$};
			\node[fill=\treecolor!\op,circle,inner sep=\sep,inner sep=\sep,draw,thick] (o3) at (5.55,1) {$+$};

			\node[fill=\treecolor!\op,circle,inner sep=\sep] (a6) at (1,2) {$\times$};
			\node (a7) at (5.5,2) {$\times$};

			\node[fill=\treecolor!\op,circle,inner sep=\sep] (o4) at (3.25,2.5)  {$+$};

			\draw (x) -- (o1) -- (nx);
			\draw (x) -- (a1) -- (o0);
			\draw (v) -- (o0);
			\draw (a1) -- (o0) -- (y);
			\draw (o1) -- (a2) -- (ny);
			\draw (nz) -- (a4) -- (nw);
			\draw (z) -- (a5) -- (w);
			\draw (a4) -- (o3) -- (a5);
			\draw (a1) -- (o2) -- (a2);
			\draw (a2) -- (a7) -- (a5);
			\draw (o2) -- (a6) -- (o3);
			\draw (a6) -- (o4) -- (a7);
		\end{tikzpicture}
		\caption{$\tree(x_3x_5x_8x_9,q_0)$}\label{fig:overview_deriv_a}
	\end{subfigure}
	\hfill
	\begin{subfigure}{0.48\textwidth}
		\centering
		\begin{tikzpicture}[yscale=1.55,xscale=0.5]
			\def\sep{1};
			\def\op{30};
			\def\treecolor{blue};

			\draw[\treecolor!\op,line width=0.2cm] (1,0) -- (0,1);
			\draw[\treecolor!\op,line width=0.2cm] (7,0) -- (6.5,0.5);
			\draw[\treecolor!\op,line width=0.2cm] (6.5,0.5) -- (6,0);
			\draw[\treecolor!\op,line width=0.2cm] (5.5,1) -- (6.5,0.5);
			\draw[\treecolor!\op,line width=0.2cm] (-1,0) -- (0.5,1.5);
			\draw[\treecolor!\op,line width=0.2cm] (0.5,1.5) -- (1,2);
			\draw[\treecolor!\op,line width=0.2cm] (1,2) -- (5.5,1);
			\draw[\treecolor!\op,line width=0.2cm] (1,2) -- (3.25,2.5);

			\node[fill=\treecolor!\op,circle,inner sep=\sep] (v) at (-1,0) {$x_1$};
			\node (y) at (0,0) {$x_2$};
			\node[fill=\treecolor!\op,circle,inner sep=\sep,inner sep=\sep,draw,thick] (x) at (1,0) {$x_3$};
			\node (nx) at (2,0) {$x_4$};
			\node (ny) at (3,0) {$x_5$};
			\node (nz) at (4,0) {$x_6$};
			\node (nw) at (5,0) {$x_7$};
			\node[fill=\treecolor!\op,circle,inner sep=\sep] (w) at (6,0) {$x_8$};
			\node[fill=\treecolor!\op,circle,inner sep=\sep] (z) at (7,0) {$x_9$};

			\node[fill=\treecolor!\op,circle,inner sep=\sep]  (o0) at (-0.5,0.5) {$+$};
			\node (o1) at (1.5,0.5) {$+$};

			\node[fill=\treecolor!\op,circle,inner sep=\sep] (a1) at (0,1) {$\times$};
			\node (a2) at (2,1) {$\times$};
			\node (a4) at (4.5,0.5) {$\times$};
			\node[fill=\treecolor!\op,circle,inner sep=\sep] (a5) at (6.5,0.5) {$\times$};

			\node[fill=\treecolor!\op,circle,inner sep=\sep]  (o2) at (0.5,1.5) {$+$};
			\node[fill=\treecolor!\op,circle,inner sep=\sep,inner sep=\sep,draw,thick]  (o3) at (5.55,1) {$+$};

			\node[fill=\treecolor!\op,circle,inner sep=\sep] (a6) at (1,2) {$\times$};
			\node (a7) at (5.5,2) {$\times$};

			\node[fill=\treecolor!\op,circle,inner sep=\sep] (o4) at (3.25,2.5)  {$+$};

			\draw (x) -- (o1) -- (nx);
			\draw (x) -- (a1) -- (o0);
			\draw (v) -- (o0);
			\draw (a1) -- (o0) -- (y);
			\draw (o1) -- (a2) -- (ny);
			\draw (nz) -- (a4) -- (nw);
			\draw (z) -- (a5) -- (w);
			\draw (a4) -- (o3) -- (a5);
			\draw (a1) -- (o2) -- (a2);
			\draw (a2) -- (a7) -- (a5);
			\draw (o2) -- (a6) -- (o3);
			\draw (a6) -- (o4) -- (a7);
		\end{tikzpicture}
		\caption{$\tree(x_1x_3x_8x_9,q_0)$}\label{fig:overview_deriv_b}
	\end{subfigure}
	\caption{The circled nodes $q_{13}$ and $q_{10}$ form the last common subtree nodeset of the two trees.}\label{figure:derivation_tree+derivation_tree}
\end{figure}

\begin{example}
Consider the $(+,\times)$ program shown Figure~\ref{figure:running_example} with the node ordering $q_0 \prec q_1 \prec \dots \prec q_{19}$. ~\ref{figure:derivation_tree+derivation_tree} (a) shows $\tree(x_3x_5x_8x_9,q_0)$. Figure~\ref{figure:derivation_tree+derivation_tree} (b) shows $\tree(x_1x_3x_8x_9,q_0)$. The two circled nodes, $q_{13}$ and $q_{10}$ form their last common subtree nodeset.
\end{example}

\begin{proposition}\label{proposition:merge}
Let $q$ and $q'$, neither of them a descendant of the other. Suppose $q = q_1 \times q_2$ be a $\times$ node. Let $\alpha = \alpha_1\alpha_2 \in \supp(q)$ with $\alpha_1 \in \supp(q_1)$ and $\alpha_2 \in \supp(q_2)$ and $\alpha' \in q'$. Then 
$\lcsn(\tree(\alpha,q),\tree(\alpha',q')) = \lcsn(\tree(\alpha_1,q_1),\tree(\alpha',q')) \uplus  \lcsn(\tree(\alpha_2,q_2),\tree(\alpha',q'))$.
\end{proposition}
\leanref[realized as the defining recursion of \texttt{lcsnC} (the \texttt{tms} clause appends the two child recursions, with $\uplus$ = \texttt{List.append}); consumed via \texttt{lcsnC.induct}, not as a standalone lemma]{ApproxDNNF.lcsnC}{ApproxDNNF/Analysis/SecondMoment/Merge.lean}

It is worth observing that $\lcsn(\tree(\alpha,q),\tree(\alpha',q'))$ forms an antichain, i.e., there is no directed path between two nodes in $\lcsn(\tree(\alpha,q),\tree(\alpha',q'))$. In this regard, for a given $\tree(\alpha,q)$, let $\tau$ be an antichain constructed over nodes of $\tree(\alpha,q)$, and we can define 
\[
I(\alpha,q,\tau) := \{ \alpha' \in \supp(q) \mid \lcsn(\tree(\alpha,q),\tree(\alpha',q)) = \tau\}	
\]

\begin{lemma}[{\cite[Lemma~4]{deColnetMeel24}}]\label{lemma:antichain_lemma}
For every $\alpha \in \supp(q)$ and  antichain $\tau$ over nodes of $\tree(\alpha,q)$, 
$$| I(\alpha,q,\tau)| \leq \frac{|\supp(q)|}{\prod_{\hat{q} \in \tau} |\supp(\hat{q})|},$$
where $\prod_{\hat{q} \in \tau} |\supp(\hat{q})| = 1$ when $\tau = \emptyset$.
\end{lemma}
\leanref[abstract graft-injection lemma; only its $V$-node instance (Lemma~\ref{lemma:antichain_lemma_V}) is used, at \texttt{mergeRNq\_antichain}]{antichain\_card\_bound}{ApproxDNNF/Analysis/SecondMoment/AntichainCard.lean}

\subsection{Sampling Trees, Cuts, and Merge
Antichains}\label{sec:sampling_trees}

The derivation tree $\tree(\alpha,q)$ records the full derivation of $\alpha$
down to the input nodes. For our analysis, the relevant part of the derivation
will stop at the nodes of $Q^0$: at such nodes the algorithm of
Section~\ref{sec:algorithm} samples directly from the support (explicitly
computed, or exactly sampleable in the case of block leaves) by a single
$\reduce$, so the random choices made strictly below $Q^0$
never influence the sets sampled at $Q^0$ and above. Anticipating this, we
define the \emph{sampling tree}.

\begin{definition} The \emph{sampling tree} $\stree(\alpha,q)$ is the the derivation tree
$\tree(\alpha,q)$ truncated at the maximal nodes of $Q^0$: every node of
$\tree(\alpha,q)$ that belongs to $Q^0$ and whose parent in the tree belongs to
$Q^{>0}$ becomes a leaf, and the nodes below it are removed. If $q \in Q^0$
then $\stree(\alpha,q)$ is the single node $q$.
\end{definition} 

All internal nodes of $\stree(\alpha,q)$ are in $Q^{>0}$ and all its leaves are in $Q^0$. Since
$\stree(\alpha,q)$ is a restriction of $\tree(\alpha,q)$, it has at most $4n$ nodes by Lemma~\ref{lemma:3n_nodes_max}.

\begin{figure}
	\centering
		\begin{tikzpicture}[yscale=1.55,xscale=0.65]
			\def\sep{1};
			\def\op{40};
			\def\treecolor{red};

			\draw[blue!\op,line width=0.2cm] (1.5,0.5) -- (2,1);
			\draw[\treecolor!\op,line width=0.2cm] (1,0) -- (1.5,0.5);
			\draw[\treecolor!\op,line width=0.2cm,path fading=south] (0.75,-0.6) -- (1,0);
			\draw[\treecolor!\op,line width=0.2cm,path fading=south] (1.25,-0.6) -- (1,0);
			\draw[blue!\op,line width=0.2cm] (2,1) -- (3,0);
			\draw[\treecolor!\op,line width=0.2cm,path fading=south] (2.75,-0.6) -- (3,0);
			\draw[\treecolor!\op,line width=0.2cm] (6.5,0.5) -- (6,0);
			\draw[\treecolor!\op,line width=0.2cm,path fading=south] (5.75,-0.6) -- (6,0);
			\draw[\treecolor!\op,line width=0.2cm,path fading=south] (6.25,-0.6) -- (6,0);
			\draw[\treecolor!\op,line width=0.2cm] (7,0) -- (6.5,0.5);
			\draw[\treecolor!\op,line width=0.2cm,path fading=south] (7.25,-0.6) -- (7,0);
			\draw[blue!\op,line width=0.2cm] (5.5,1) -- (6.5,0.5) ;
			\draw[blue!\op,line width=0.2cm] (0.5,1.5) -- (2,1);
			\draw[blue!\op,line width=0.2cm] (0.5,1.5) -- (1,2);
			\draw[blue!\op,line width=0.2cm] (1,2) -- (5.5,1);
			\draw[blue!\op,line width=0.2cm] (1,2) -- (3.25,2.5);

			\node (v) at (-1,0) {$\times$};
			\node (y) at (0,0) {$\times$};
			\node[fill=\treecolor!\op,circle,inner sep=\sep] (x) at (1,0) {$\times$};
			\node (nx) at (2,0) {$\times$};
			\node[fill=blue!\op,circle,inner sep=\sep] (ny) at (3,0) {$+$};
			\node (nz) at (4,0) {$+$};
			\node (nw) at (5,0) {$+$};
			\node[fill=\treecolor!\op,circle,inner sep=\sep] (w) at (6,0) {$\times$};
			\node[fill=\treecolor!\op,circle,inner sep=\sep] (z) at (7,0) {$+$};
			
			\draw[path fading=south] (v) -- (-1.25,-0.6);
			\draw[path fading=south] (v) -- (-0.75,-0.6);
			\draw[path fading=south] (y) -- (-0.25,-0.6);
			\draw[path fading=south] (y) -- (0.25,-0.6);
			\draw[path fading=south] (x) -- (0.75,-0.6);
			\draw[path fading=south] (x) -- (1.25,-0.6);
			\draw[path fading=south] (nx) -- (1.75,-0.6);
			\draw[path fading=south] (nx) -- (2.25,-0.6);
			\draw[path fading=south] (ny) -- (2.75,-0.6);
			\draw[path fading=south] (ny) -- (3.25,-0.6);
			\draw[path fading=south] (nz) -- (3.75,-0.6);
			\draw[path fading=south] (nz) -- (4.25,-0.6);
			\draw[path fading=south] (nw) -- (4.75,-0.6);
			\draw[path fading=south] (nw) -- (5.25,-0.6);
			\draw[path fading=south] (w) -- (5.75,-0.6);
			\draw[path fading=south] (w) -- (6.25,-0.6);
			\draw[path fading=south] (z) -- (6.75,-0.6);
			\draw[path fading=south] (z) -- (7.25,-0.6);

			\node (o0) at (-0.5,0.5) {$+$};
			\node[fill=blue!\op,circle,inner sep=\sep] (o1) at (1.5,0.5) {$+$};

			\node (a1) at (0,1) {$\times$};
			\node[fill=blue!\op,circle,inner sep=\sep] (a2) at (2,1) {$\times$};
			\node (a4) at (4.5,0.5) {$\times$};
			\node[fill=blue!\op,circle,inner sep=\sep] (a5) at (6.5,0.5) {$\times$};

			\node[fill=blue!\op,circle,inner sep=\sep] (o2) at (0.5,1.5) {$+$};
			\node[fill=blue!\op,circle,inner sep=\sep] (o3) at (5.55,1) {$+$};

			\node[fill=blue!\op,circle,inner sep=\sep] (a6) at (1,2) {$\times$};
			\node (a7) at (5.5,2) {$\times$};

			\node[fill=blue!\op,circle,inner sep=\sep] (o4) at (3.25,2.5)  {$+$};

			\draw (x) -- (o1) -- (nx);
			\draw (x) -- (a1) -- (o0);
			\draw (v) -- (o0);
			\draw (a1) -- (o0) -- (y);
			\draw (o1) -- (a2) -- (ny);
			\draw (nz) -- (a4) -- (nw);
			\draw (z) -- (a5) -- (w);
			\draw (a4) -- (o3) -- (a5);
			\draw (a1) -- (o2) -- (a2);
			\draw (a2) -- (a7) -- (a5);
			\draw (o2) -- (a6) -- (o3);
			\draw (a6) -- (o4) -- (a7);

			\draw[lightgray,dashed] (-2.25,0.25) -- (2,0.25) to[out=0,in=180] (2.9,-0.25) -- (5.1,-0.25) to[out=0,in=180] (6.3,0.65) -- (8,0.65);
			\draw[lightgray,dashed] (-2.75,0.75) -- (7.8,0.75);
			\draw[lightgray,dashed] (-2.75,1.25) -- (7.8,1.25);
			\draw[lightgray,dashed] (-2.75,1.75) -- (2,1.75) to[out=0,in=180] (5,2.15) -- (7.8,2.15);
			\draw[lightgray,dashed] (-2.75,2.25) -- (7.8,2.25);
			\draw[lightgray,dashed] (-2.75,2.75) -- (8,2.75);
			
			\draw[-latex,gray] (-2.75,-0.6) to node[midway,left] {$Q^0$} (-2.75,0.75);
			\draw[latex-latex,gray] (-2.75,0.75) to node[midway,left] {$Q^1$} (-2.75,1.25);
			\draw[latex-latex,gray] (-2.75,1.25) to node[midway,left] {$Q^2$} (-2.75,1.75);
			\draw[latex-latex,gray] (-2.75,1.75) to node[midway,left] {$Q^3$} (-2.75,2.25);
			\draw[latex-latex,gray] (-2.75,2.25) to node[midway,left] {$Q^4$} (-2.75,2.75);
			\draw[latex-latex,gray] (8,0.65) to node[midway,right] {$V$} (8,2.75);
		\end{tikzpicture}
		\caption{A sampling tree}\label{fig:stree}
\end{figure}
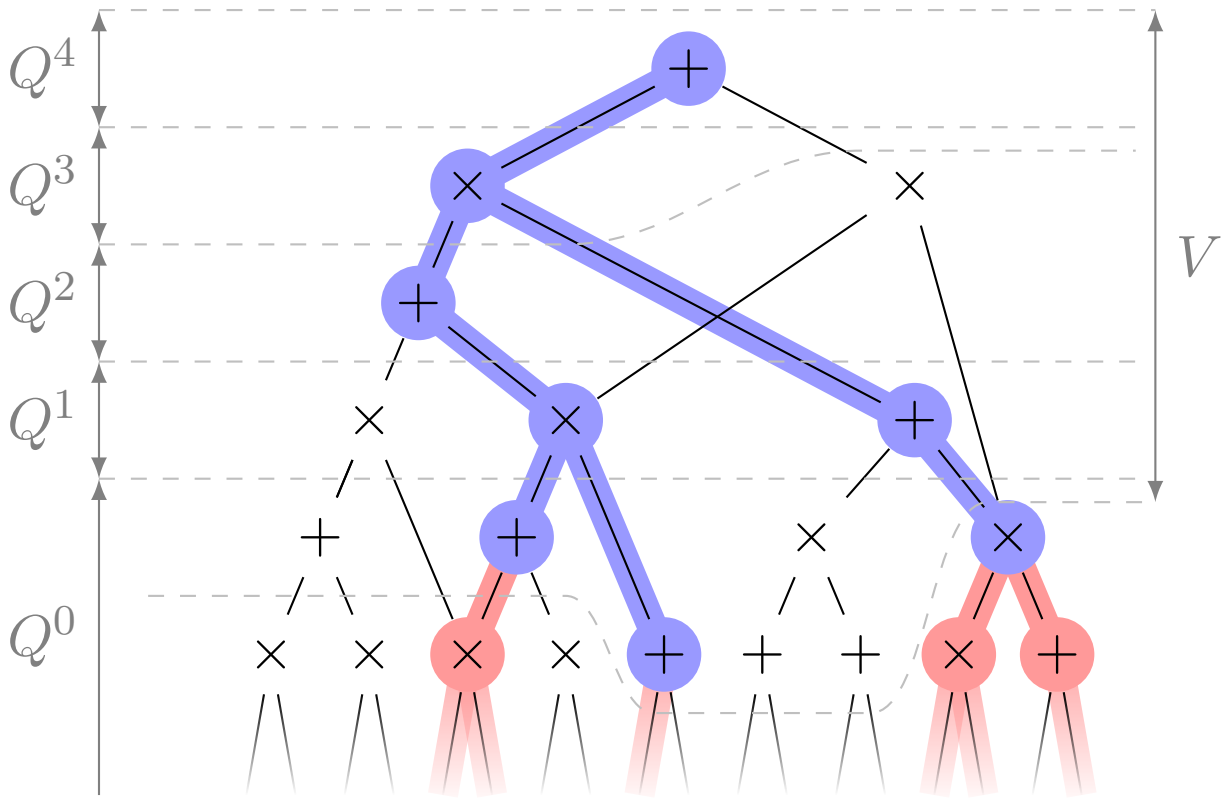

\begin{example}
Figure~\ref{fig:stree} shows the top of a $(+,\times)$-program with a derivation tree highlighted. The stree for this derivation tree is the subtree restricted to the blue nodes.
\end{example}

Recall the set $V := \{\hat q \in \calP : |\supp(\hat q)| > 16n\}$ of nodes of
large support (Section~\ref{sec:definitions}); these are exactly the nodes at
which the algorithm of Section~\ref{sec:algorithm} uses randomness (that is,
$p(\hat q) < 1$). Since the support size is non-decreasing from a node to its
ancestors, the $V$-nodes of $\tree(\alpha,q)$ form an upward-closed subtree
containing the root (when $q \in V$).

\paragraph{Cuts.} For $q \in Q^i$, $\alpha \in \supp(q)$ and $0 \leq j \leq i$,
                  the \emph{cut at level $j$}, written $\cut_j(\alpha,q)$, is
                  the antichain of the maximal nodes of $\stree(\alpha,q)$ of
                  effective height at most $j$. In particular $\cut_i(\alpha,q)
                  = \{q\}$ and $\cut_0(\alpha,q)$ is the set of leaves of
                  $\stree(\alpha,q)$. Going from $\cut_j(\alpha,q)$ to
                  $\cut_{j-1}(\alpha,q)$ amounts to replacing every node of
                  effective height exactly $j$ in the cut by its children in
                  $\stree(\alpha,q)$.

\paragraph{Merge antichains.} Let $\alpha,\beta \in \supp(q)$ with $\alpha \neq \beta$. The common randomness of our algorithm behind the events ``$\alpha$ is sampled at $q$'' and ``$\beta$ is sampled at $q$'' is that used for the pairs (node, monomial) common to the two derivations: at a node $\hat q$ lying in both $\stree(\alpha,q)$ and $\stree(\beta,q)$, the same coin tosses are used for both events if and only if $\alpha_{\hat q} = \beta_{\hat q}$, where $\alpha_{\hat q}$ denotes the restriction of $\alpha$ to $\var(\hat q)$; and when $\alpha_{\hat q} = \beta_{\hat q}$, the subtrees of $\stree(\alpha,q)$ and $\stree(\beta,q)$ rooted at $\hat q$ coincide. The \emph{merge antichain} is defined as
\[
    \merge(\alpha,\beta) := \lcsn(\tree(\alpha,q),\tree(\beta,q)) \cap V \cap \stree(\alpha,q),
\]
i.e., the maximal common subtree nodes that carry randomness and are visible
  in the sampling trees. The set of nodes of $\stree(\alpha,q)$ at which the
  two events share coins is exactly the set of $V$-nodes of $\stree(\alpha,q)$
  lying at or below a node of $\merge(\alpha,\beta)$, and below any node of
  $\merge(\alpha,\beta)$ the two sampling trees are identical. When $\merge(\alpha,\beta) = \emptyset$, the two
  events are independent.\\

For $\alpha \in \supp(q)$ and $\tau$ an antichain of $V$-nodes of
$\stree(\alpha,q)$, define
\[
    \Iv(\alpha,q,\tau) := \{ \beta \in \supp(q) \mid \merge(\alpha,\beta) = \tau\}.
\]
The sets $\Iv(\alpha,q,\tau)$, for $\tau$ ranging over the antichains of
  $V$-nodes of $\stree(\alpha,q)$ distinct from $\{q\}$, partition
  $\supp(q)\setminus\{\alpha\}$ (note that $\merge(\alpha,\beta) = \{q\}$ would
  require $\alpha_q = \beta_q$, i.e., $\alpha = \beta$). The proof of
  Lemma~\ref{lemma:antichain_lemma} applies verbatim to these classes (it only
  uses that all members of the class agree with $\alpha$ on $\var(\hat q)$ for
  every $\hat q \in \tau$, and that distinct classes are disjoint) and yields:
\begin{lemma}\label{lemma:antichain_lemma_V}
    For every $\alpha \in \supp(q)$ and antichain $\tau$ of $V$-nodes of $\stree(\alpha,q)$, $$
|\Iv(\alpha,q,\tau)| \leq \frac{|\supp(q)|}{\prod_{\hat{q} \in \tau} |\supp(\hat{q})|},
$$
where $\prod_{\hat{q} \in \tau} |\supp(\hat{q})| = 1$ when $\tau = \emptyset$.
\end{lemma}
\leanref{mergeRNq\_antichain}{ApproxDNNF/Analysis/SecondMoment/MergeAntichainBounds.lean}

\section{The Algorithm}\label{sec:algorithm}

In this section, we present our algorithm, $\approxMCDNNF$, which takes as input a multilinear and homogeneous $(+,\times)$ program $\calP$ of degree $n$, possibly with block leaves (Section~\ref{sec:extension}), a tolerance $\varepsilon$, and a confidence $\delta$, and returns an estimate of $|\supp(\calP)|$. For \#DNNF, the input is the extension $\widetilde{\calP_\varphi}$ of the syntactic program of the (not necessarily smooth) circuit $\varphi$, so that $|\supp(\calP)| = |\mods(\varphi)|$ by Lemma~\ref{lemma:extension}; for support counting on an ordinary program, no block leaf is present and the description below simplifies accordingly.

\subsection{Algorithm Description}\label{sec:algorithm_description}

$\approxMCDNNF$ processes the nodes of $\calP$ bottom-up, in height order, so that a node is processed after all its children. For every node $q$, the algorithm computes:
\begin{itemize}
\item[•] an estimate $p(q)$, which seeks to approximate $\min\!\big(1,\frac{16n}{|\supp(q)|}\big)$, and
\item[•] $\nsnt$ \emph{sample sets} $S^1(q),\dots,S^{\nsnt}(q)$, all subsets of $\supp(q)$.
\end{itemize}
Both $p(q)$ and the sets $S^r(q)$ are computed using the randomized procedure ``$\reduce$'', and are therefore random variables. Given a set $S$ and $0 \leq p \leq 1$, $\reduce(S,p)$ returns a subset of $S$ wherein each element is kept with probability $p$, independently of the other elements and of everything else.

\begin{algorithm}[H]
	\begin{algorithmic}[1]
		\STATE $S' \leftarrow \emptyset$
		\STATE \textbf{for} $s \in S$ \textbf{do} add $s$ to $S'$ with probability $p$
		\STATE return $S'$
	\end{algorithmic}
	\caption{$\reduce(S,p)$}
\end{algorithm}
\leanref[transcribed with the randomness made external as a coin oracle ($\reduce$ keeps each $t$ iff its coin $<p$); \texttt{Faithful.opS\_iff\_inS} then proves the operational sample sets equal the analyzed coin model's \texttt{inS} predicate pointwise]{Pseudocode.reduce}{ApproxDNNF/Model/Pseudocode.lean}

The sample sets are constructed so that, ideally, for every $\alpha \in \supp(q)$\footnote{Expression (\ref{eq:fallacious_p}) is not quite correct since the left-hand side is a fixed real number while the right-hand side is a random variable; the rigorous counterpart, $\Ex[p(q)^{-1}\mathbbm{1}_{\alpha \in S^r(q)}] = 1$, is established in the analysis} 
\begin{align}\label{eq:fallacious_p}
``\Pr[\alpha \in S^r(q)] = p(q)\text{''}
\end{align}  Consequently, if $p(q)$ is a good estimate of $\frac{16n}{|\supp(q)|}$, then each $S^r(q)$ contains around $16n$ elements in expectation.

\paragraph{Main loop.} $\approxMCDNNF$ (Algorithm~\ref{algorithm:counter}) starts by setting the parameters (Lines~1--\ref{line:parameters}) and by computing, once and for all, the supports of the nodes of $Q^0$ (Line~\ref{line:preprocessing}). If the support of the root is small enough to be enumerated, the exact count is returned (Line~\ref{line:exact_root}). Otherwise, the algorithm computes $m$ estimates $\mathsf{est}_1,\dots,\mathsf{est}_m$ of $|\supp(q)|$ and returns their median (Line~\ref{line:median}); the median amplifies the constant success probability of a single estimate to $1 - \delta$. We refer to one iteration of the body of the outer loop, i.e., Lines~\ref{line:core_start}--\ref{line:final_estimate}, as $\approxMCDNNFcore$. $\approxMCDNNFcore$ visits the nodes in height order. Nodes of $Q^0$ are processed in a specific way (Lines~\ref{line:p(q)_height_zero},~\ref{line:S(q)_height_zero}) which we describe next; since they have small support, we can afford brute force treatment. The remaining nodes are dispatched to  $\OrEstimateSample$ (Algorithm~\ref{algorithm:plus}) or $\AndEstimateSample$ (Algorithm~\ref{algorithm:times}) according to their type (Line~\ref{line:dispatch}).

\paragraph{Effective height zero.} The nodes of $Q^0$ are handled exactly. For those with $|\supp(q)| \leq 16n|\calP|^2$ this is done by brute force: their supports are computed exactly, bottom-up, following the rules $\supp(q) = \{x\}$ for a variable node labeled $x$, $\supp(q) = \bigcup_{c} \supp(c)$ with $c \in \children(q)$ for a $+$ node, and $\supp(q) = \supp(q_1) \otimes \supp(q_2)$ for a $\times$ node; since the support size never decreases from a node to its parent, each enumeration is stopped as soon as it exceeds $16n|\calP|^2$ monomials (block leaves contribute their known size $2^{|D|}$ to this bookkeeping without being enumerated). For such $q$, the algorithm then sets $p(q)$ to the $\min\!\big(1,\frac{16n}{|\supp(q)|}\big)$ and samples $S^r(q) = \reduce(\supp(q),p(q))$ directly from the support. The remaining nodes of $Q^0$ are the block leaves $b_D$ with $2^{|D|} > 16n|\calP|^2$: there too $p(b_D) = \min\!\big(1,\frac{16n}{2^{|D|}}\big)$ is exact, and $S^r(b_D) = \reduce(\supp(b_D),p(b_D))$ is drawn directly, in expected time $O(n|D|)$ per set and without enumerating the $2^{|D|}$ monomials, by exact sampleability (Section~\ref{sec:extension}). This is the only point where block leaves receive any special treatment.

\paragraph{Higher effective height.} For a node $q \in Q^{>0}$ with $\children(q) = (q_1,\dots,q_k)$, the estimates and sample sets of the children are available when $q$ is processed, and both $+$ nodes and $\times$ nodes are handled by the same three-step scheme:
\begin{enumerate}[leftmargin=*]
\item construct intermediate sample sets $\widehat{S}^1(q),\dots,\widehat{S}^{\nsnt}(q) \subseteq \supp(q)$ from the children's sets $S^r(q_i)$, each of which ideally satisfies for every $\alpha \in \supp(q)$, \begin{align}\label{eq:fallacious_rho}
``\Pr[\alpha \in \widehat S^r(q)] = \rho(q)\text{''}
\end{align} for a sampling probability $\rho(q)$ determined by the children's estimates $p(q_i)$;
\item feed the sizes $|\widehat{S}^1(q)|,\dots,|\widehat{S}^{\nsnt}(q)|$ to a median-of-means estimator to obtain $\hat\rho(q)$, an estimate of $\frac{16n}{|\supp(q)|}$, and set 
\begin{align}\label{eq:p_is_min}
p(q) = \min(\rho(q),\hat\rho(q));
\end{align}
\item re-sample $S^r(q) = \reduce\big(\widehat{S}^r(q),\frac{p(q)}{\rho(q)}\big)$.
\end{enumerate}
Setting $p(q)$ as in (\ref{eq:p_is_min}) ensures that step 3 uses a probability for the second parameter of the reduce. (\ref{eq:p_is_min}) is also justified since $|\supp(q)| \geq |\supp(q_i)|$ holds for every child $q_i$, so that, when each child's estimate $p(q_i)$ accurate, the target $16n/|\supp(q)|$ is at most roughly $\rho(q)$. After step 3, if (\ref{eq:fallacious_rho}) held, then (\ref{eq:fallacious_p}) holds. The two node types $+$ and $\times$ differ only in step 1, in how $\rho(q)$ and the sets $\widehat{S}^r(q)$ are obtained; details are provided next, when describing $\OrEstimateSample$ and $\AndEstimateSample$. Running step 2 at $\times$ nodes --- rather than combining the children's estimates deterministically, as done in~\cite{deColnetMeel24} --- is the crucial difference with prior work: estimation errors are re-centered at every node instead of compounding multiplicatively along the depth of $\calP$, and neither depth reduction nor rounding of the estimates is needed. 

\paragraph{EstimateUnion.} 
Consider a $+$ node $q = q_1 + \dots + q_k$ with $q_1 \prec \dots \prec q_k$. $\OrEstimateSample$ sets $\rho(q) = \min(p(q_1),\dots,p(q_k))$ and re-samples each $S^r(q_i)$ at probability $\frac{\rho(q)}{p(q_i)}$ (Line~\ref{line:plus_resample}), so that all children contribute samples at the common probability $\rho(q)$. Each monomial sampled for the children is in the support of $q$, but the supports of $q$'s children may overlap and a monomial lying in the supports of several children could enter $\widehat{S}^r(q)$ through each of them, giving it an undue advantage over monomials covered by a single child. The \emph{union step} (Line~\ref{line:plus_union}) counters this issue: the monomial $\alpha$ coming from $q_i$ is added to $\widehat{S}^r(q)$ if and only if $q_i$ is the \emph{first} child (with respect to $\prec$) whose support contains $\alpha$. This re-sample-then-union scheme is inspired by~\cite{MVC21}; an efficient implementation of the membership tests it requires is the object of Section~\ref{sec:caching}. Next is the median-of-means: the $\nsnt$ estimates $\rho(q)^{-1}|\widehat{S}^1(q)|,\dots,\rho(q)^{-1}|\widehat{S}^{\nsnt}(q)|$ of $|\supp(q)|$ are partitioned into $n_t$ blocks of $n_s$ estimates; the block means $Y_{b}(q)$ are computed  (Line~\ref{line:or_block_means}), and $\hat\rho(q)$ is set to $16n$ divided by their median (Line~\ref{line:or_median_of_means}). We then compute $p(q) = \min(\rho(q),\hat\rho(q))$ (Line~\ref{line:or_take_min}) and we finish with the re-sampling (step 3, Line~\ref{line:or_final_reduce}).

\paragraph{EstimateProduct.} Consider a $\times$ node $q = q_1 \times q_2$. $\AndEstimateSample$ sets $\rho(q) = p(q_1)\cdot p(q_2)$ and $\widehat{S}^r(q) = S^r(q_1) \otimes S^r(q_2)$ (Line~\ref{line:and_join}). The multilinearity of $\calP$ guarantees that the cross product creates no duplicate and that every $\alpha \in \supp(q)$ factors uniquely as $\alpha = \alpha_1\alpha_2$ with $\alpha_i \in \supp(q_i)$ (Proposition~\ref{fact:product_are_decomposable}); consequently $\alpha \in \widehat{S}^r(q)$ if and only if $\alpha_1 \in S^r(q_1)$ and $\alpha_2 \in S^r(q_2)$, which ideally happens with probability $p(q_1)p(q_2) = \rho(q)$. So the cross product is duplicate-free. The remainder of the procedure: median-of-mean (Line~\ref{line:and_block_means},~\ref{line:and_median_of_means}), computing $p(q)$ (Line~\ref{line:and_take_min}), and re-sampling (Line~\ref{line:and_final_reduce}), is identical to $\OrEstimateSample$.

\paragraph{Interrupt.} While we control the \emph{expected} size of the sample sets, individual sets may nonetheless grow large and degrade the running time. To guarantee a polynomial running time, $\approxMCDNNFcore$ is interrupted whenever the total size of the sample sets exceeds the threshold $\theta$ (Line~\ref{line:interrupt}), in which case the current estimate is left at $\mathsf{est}_j = 0$. We show in Section~\ref{sec:analysis} that an interruption occurs with probability at most $1/8$.\\

Finally, it is worth noting the magnitude of the parameters: $n_s = O(\varepsilon^{-2})$ and $n_t = O(\log |\calP|)$, whereas the analysis of~\cite{deColnetMeel24} required $n_s = O(n^6\varepsilon^{-2})$ and $n_t = O(n|\calP|)$.

\begin{algorithm}[h]
	\begin{algorithmic}[1]
		\STATE $n = \deg(\calP)$, \; $\varepsilon' = \min(\varepsilon,1)$, \; $\kappa = \varepsilon'/2$
		\STATE $n_s = \lceil 18/\kappa^2 \rceil$, \; $n_t = \lceil 5\ln(16 |\calP|) \rceil$, \; $\theta = \lceil 256(1 + \kappa)\, n\, n_sn_t |\calP|\rceil$, \; $m = \lceil 8\ln(1/\delta) \rceil$ \label{line:parameters}
		\STATE compute $\supp(q)$ for every $q$ with $|\supp(q)| \leq 16n|\calP|^2$, i.e., for every $q \in Q^0$ \label{line:preprocessing}
		\STATE $o = $ root node of $\calP$
		\STATE \textbf{if} $|\supp(o)| \leq 16n|\calP|^2$ \textbf{then return} $|\supp(o)|$ \hfill $\triangleright$ \footnotesize Exact count for small supports \normalsize \label{line:exact_root}
		\FOR{$1 \leq j \leq m$} \label{line:outer_loop}
		\STATE $\mathsf{est}_j = 0$ \label{line:core_start}
		\FOR{$q \in \textup{sorted}(Q,\textup{height})$}
		\IF{$q \in Q^0$}\label{line:not_enough_monomials}
			\STATE $p(q) = \min\!\big(1,\frac{16n}{|\supp(q)|}\big)$
			\hfill
			 $\triangleright$ \footnotesize Nodes of small support \normalsize \label{line:p(q)_height_zero}
				\STATE \textbf{for} $1 \leq r \leq \nsnt$ \textbf{do} $S^r(q) = \reduce(\supp(q),p(q))$ \label{line:S(q)_height_zero}
		\ELSE
		\STATE \textbf{if} $q$ is a $\times$ node \textbf{then} $\AndEstimateSample(q)$ \textbf{else} $\OrEstimateSample(q)$ \label{line:dispatch}
		\ENDIF
		\STATE \textbf{if} $\sum_{r \in [\nsnt]}\sum_{q' \in Q} |S^r(q')| \geq \threshold$
		\textbf{then skip} to the next iteration of Line~\ref{line:outer_loop}
		\hfill  $\triangleright$  \footnotesize Interrupt \normalsize\label{line:interrupt}
   \ENDFOR
		 \STATE $\mathsf{est}_j = \frac{16n}{ p(o)}$ \label{line:final_estimate}
		\ENDFOR
		\RETURN $\median(\mathsf{est}_1,\dots,\mathsf{est}_m)$ \label{line:median}
	\end{algorithmic}
	\caption{$\approxMCDNNF(\calP,\varepsilon,\delta)$}\label{algorithm:counter}
\end{algorithm}
\leanref[the pseudocode is transcribed line by line, every \texttt{line:} label cross-referenced and with no proofs (the audit surface); the returned estimate is \texttt{Pseudocode.counter}, and the certified run/output objects are \texttt{dnnfCountOutputReal}/\texttt{dnnfCountRunReal} of \texttt{CountDNNFEntry}]{Pseudocode.counter}{ApproxDNNF/Model/Pseudocode.lean}

\begin{algorithm}[H]
	\begin{algorithmic}[1]
		\STATE Let $\children(q) = (q_1,\dots,q_k)$ with $q_1 \prec \dots \prec q_k$
		\STATE $\rho(q) = \min(p(q_1),\dots,p(q_k))$ \label{line:plus_rho}
		\STATE \textbf{for} $1 \leq r \leq \nsnt$ and $1 \leq i \leq k$ \textbf{do } $\bar{S}^r(q,q_i) = \reduce\big(S^r(q_i),\frac{\rho(q)}{p(q_i)}\big)$ \hfill  $\triangleright$  \footnotesize Re-sample \normalsize \label{line:plus_resample}
		\STATE \textbf{for} $1 \leq r \leq \nsnt$ \textbf{do } $\widehat{S}^r(q) = \bigcup_{i \in [k]}\left(\bar{S}^r(q,q_i) \setminus \left(\supp(q_1) \cup \dots \cup \supp(q_{i-1})\right)\right)$ \hfill  $\triangleright$ \footnotesize Union step \normalsize\label{line:plus_union}
		\STATE \textbf{for} $1 \leq b \leq n_t$ \textbf{do }$Y_{b}(q) = \frac{1}{n_s\,\rho(q)}\sum_{r = (b-1)n_s+1}^{b\, n_s}|\widehat{S}^{r}(q)|$ \hfill $\triangleright$  \footnotesize Block means \normalsize \label{line:or_block_means}
		\STATE $\hat\rho(q) = \frac{16 n}{\median(Y_1(q),\dots,Y_{n_t}(q))}$ \label{line:or_median_of_means}
		\STATE $p(q) = \min(\rho(q),\hat\rho(q))$ \label{line:or_take_min}
	\STATE \textbf{for} $1 \leq r \leq \nsnt$ \textbf{do }$S^r(q) = \reduce\big(\widehat{S}^r(q),\frac{p(q)}{\rho(q)}\big)$ \hfill $\triangleright$  \footnotesize Re-sample \label{line:or_final_reduce}
	\end{algorithmic}
	\caption{$\OrEstimateSample(q)$}\label{algorithm:plus}
\end{algorithm}
\leanref[step~1 (the first-cover union) is \texttt{orShat}/\texttt{firstCoverUnion}; the shared steps~2--3 (median-of-means \texttt{step}, re-sample \texttt{sSet}) are common to both node types]{Pseudocode.orShat}{ApproxDNNF/Model/Pseudocode.lean}

\begin{algorithm}[H]
	\begin{algorithmic}[1]
		\STATE Let $\children(q) = (q_1,q_2)$
		\STATE $\rho(q) = p(q_1)\cdot p(q_2)$ \label{line:times_rho}
		\STATE \textbf{for} $1 \leq r \leq \nsnt$ \textbf{do }
		$\widehat{S}^r(q) = S^r(q_1) \otimes S^r(q_2)$ \hfill $\triangleright$  \footnotesize Merge children samples \normalsize \label{line:and_join}
		\STATE \textbf{for} $1 \leq b \leq n_t$ \textbf{do }$Y_{b}(q) = \frac{1}{n_s\,\rho(q)}\sum_{r = (b-1)n_s+1}^{b\, n_s}|\widehat{S}^{r}(q)|$ \hfill $\triangleright$  \footnotesize Block means \normalsize \label{line:and_block_means}
		\STATE $\hat\rho(q) = \frac{16 n}{\median(Y_1(q),\dots,Y_{n_t}(q))}$
		 \hfill $\triangleright$  \footnotesize Median of means \normalsize  \label{line:and_median_of_means}
		 \STATE $p(q) = \min(\rho(q),\hat\rho(q))$   \label{line:and_take_min}
		\STATE \textbf{for} $1 \leq r \leq \nsnt$ \textbf{do }$S^r(q) = \reduce\big(\widehat{S}^r(q),\frac{p(q)}{\rho(q)}\big)$ \hfill $\triangleright$  \footnotesize Re-sample \normalsize \label{line:and_final_reduce}
	\end{algorithmic}
	\caption{$\AndEstimateSample(q)$}\label{algorithm:times}
\end{algorithm}
\leanref[step~1 is the corrected cross product \texttt{andShat}; steps~2--3 (\texttt{step}/\texttt{sSet}) are the same shared code as $\OrEstimateSample$, so only step~1 differs between the two node types]{Pseudocode.andShat}{ApproxDNNF/Model/Pseudocode.lean}

\subsection{Implicit Cross Products}\label{sec:implicit_cross_product}

In $\AndEstimateSample$, the cost of computing the cross product $\widehat S^r(q) = S^r(q_1) \otimes S^r(q_2)$ can be avoided. All cross products are done implicitly.

First, the size of the $\widehat{S}^r(q)$, which we need to compute the block means $Y_b(q)$, is available in constant time as $|\widehat S^r(q)| = |S^r(q_1)|\cdot|S^r(q_2)|$ without actually doing the cross product. 

Second, to get $S^r(q) = \reduce(\widehat{S}^r(q), p(q)/\rho(q))$ without actually computing $\widehat{S}^r(q)$, we first get the number $k = |S^r(q)|$ of elements that survive the $\reduce$ operation as $k \sim \mathrm{Binomial}(|\widehat{S}^r(q)|,p(q)/\rho(q))$. Next, we pick $k$ distinct pairs $(\alpha,\beta) \in S^r(q_1) \times S^r(q_2)$ and add each $\alpha\beta$ to $S^r(q)$.  So the $\reduce$ operation is done in time proportional to the number of survivors, $|S^r(q)|$. Since the total number of samples in a run of $\approxMCDNNFcore$ stays below $O(\theta)$, the cumulated runtime of the $\reduce$ operations made by all calls to $\AndEstimateSample$ during one run of $\approxMCDNNFcore$ is in $O(\theta)$. 

\subsection{Membership Check and Caching}\label{sec:caching}

In this section, we call $E$ the number of edges of $\calP$ and $N$ the number of nodes of $\calP$.

The inner loop of $\OrEstimateSample$ is the union step of Line~\ref{line:plus_union}
\begin{align}\label{eq:union_step}
\bigcup_{i = 1}^k \big(\bar S^r(q,q_i) \setminus (\supp(q_1) \cup \dots \cup \supp(q_{i-1}))\big).
\end{align} 
For each a monomial $\alpha$ sampled through the child $q_i$ of a $+$ node $q$, we must decide whether $\alpha \in \supp(q_j)$ for the earlier siblings $q_j \prec q_i$. Answering a single such query from scratch amounts to evaluating, over the sub-program rooted at $q_j$, whether $\alpha$ can be derived, which takes time proportional to the number of edges below $q_j$, i.e., $O(E)$ in the worst case. In the naive implementation of the union step (\ref{eq:union_step}) where the membership checks are independent, for each $\alpha$ sampled at a state $q_i$ we may have to test whether $\alpha \in \supp(q')$ for every sibling $q'$ of $q_i$. For instance, for $\alpha$ sampled at $q_3$ in Figure~\ref{fig:cache}, we could have to do a membership test for every edge in thick red. Caching the result of each query to avoid computing the same query twice, that would be $O(N)$ membership check for every monomial sampled, hence a total cost in 
$$
O(EN\theta)
$$

\begin{figure}
\centering
\begin{tikzpicture}
\node[draw,label={north:$p_1$}, very thick, red, circle, inner sep=1pt] (p1) at (0,0) {$+$};
\node[draw,label={north:$p_2$}, very thick, red, circle, inner sep=1pt] (p2) at (1,0) {$+$};
\node[label={north:$p_3$}] (p3) at (2,0) {$+$};
\node[draw, label={north:$p_4$}, very thick, red, circle, inner sep=1pt] (p4) at (3,0) {$+$};

\node[label={south:$q_1$}] (t1) at (-0.5,-1) {$\times$};
\node[label={south:$q_2$}] (t2) at (0.5,-1) {$\times$};
\node[draw, very thick, red, circle, inner sep=1pt,label={south:$q_3$}] (t3) at (1.5,-1) {$\times$};
\node[label={south:$q_4$}] (t4) at (2.5,-1) {$\times$};
\node[label={south:$q_5$}] (t5) at (3.5,-1) {$\times$};

\draw[red,very thick] (p1) -- (t1);
\draw[red,very thick] (p1) -- (t2);
\draw (p1) -- (t3);

\draw[red,very thick] (p2) -- (t2);
\draw (p2) -- (t3);

\draw (p3) -- (t2);
\draw (p3) -- (t4);
\draw (p3) -- (t5);

\draw (p4) -- (t3);
\draw[red,very thick] (p4) -- (t5);
\end{tikzpicture}
\caption{}\label{fig:cache}
\end{figure}

There are hints that a monomial is not in the support of a node $q$. In an \emph{unambiguous} $(+,\times)$ program, all monomials in the support of $q$ have the same size $k_q$, which is easily computed in in $O(E)$ arithmetic operations beforehand. If $|\alpha| \neq k_q$, then $\alpha \not\in \supp(q)$. Also, if some variables of $\alpha$ do not appear below $q$, i.e., $\var(\alpha) \nsubseteq \var(q)$, then $\alpha \not\in \supp(q)$.  Testing $|\alpha| = k_q$ does not require any specific mechanism, it is a single arithmetic operation. Deciding whether $\var(\alpha) \subseteq \var(q)$ takes time $O(n)$ using sorted variable lists. 
Thus, the cache is checked only after we have done these two tests. The cache stores bits
\begin{equation}\label{equation:cache_correctness}
\cache(q, \beta) \;=\; \mathbbm{1}_{\beta \,\in\, \supp(q)}
\qquad \text{for monomials } \beta \text{ over } \var(q),
\end{equation}
with entries created only for projections $\beta = \alpha_{q}$ of monomials $\alpha$ that the algorithm actually samples. The membership query is resolved by
\begin{equation}\label{equation:top_level_query}
\begin{split}
\alpha \in \supp(q_j) \iff{}& |\alpha | = k_{q_j}\; \text{ and }\; \var(\alpha) \subseteq \var(q_j) \\
&\text{ and }\; \cache(q_j,\alpha_{q_j}) = 1.
\end{split}
\end{equation}
Note that $\var(\alpha) \subseteq \var(q_j)$ implies $\alpha_{q_j} = \alpha$. 
Cache entries are computed lazily, by the following rules, and memoized:
\begin{itemize}
\item[•] if $q$ is a variable node labeled $x$: $\cache(q,\beta) = \mathbbm{1}_{\beta = x}$;
\item[•] if $q$ is a block leaf $b_D$: $\cache(q,\beta) = 1$ if and only if $\beta$ selects exactly one variable per block of $D$, an $O(|D|)$ test that requires no cache entry at all;
\item[•] if $q \in Q^0$ is neither a variable node nor a block leaf: $\supp(q)$ has been computed explicitly on Line~\ref{line:preprocessing} of $\approxMCDNNF$ and is stored in a dictionary, so $\cache(q,\beta)$ is a single lookup;
\item[•] if $q = c_1 \times c_2$ is a $\times$ node in $Q^{>0}$: since $\var(q) = \var(c_1) \uplus \var(c_2)$ and $\supp(q) = \supp(c_1)\otimes\supp(c_2)$ (Proposition~\ref{fact:product_are_decomposable}), a monomial $\beta$ over $\var(q)$ factors uniquely as $\beta = \beta_{c_1}\beta_{c_2}$ and
\[
\cache(q,\beta) = \cache(c_1,\beta_{c_1}) \land \cache(c_2,\beta_{c_2});
\]
\item[•] if $q = c_1 + \dots + c_l$ is a $+$ node in $Q^{>0}$: $\beta \in \supp(q)$ if and only if $\beta \in \supp(c_h)$ for some $h$, which requires all variables of $\beta$ to be among $\var(c_h)$, so
\[
\cache(q,\beta) = \bigvee_{h \in [l]} \left(\mathbbm{1}_{\var(\beta) \subseteq \var(c_h)} \land \cache(c_h,\beta_{c_h})\right),
\]
where again $\beta_{c_h} = \beta$ whenever the containment holds.
\end{itemize}

In the recursive computation of $\cache(q,\alpha)$, the local cost at node $q$ costs $O(1)$ lookups for $q \in Q^0$ nodes, $O(|D|) = O(n)$ for a block leaf $b_D$, $O(1)$ lookups for a $\times$ node, and $O(\mathrm{fanin}(q))$ lookups and $O(n)$-time containment tests for a $+$ node. Now say that, in the course of $\approxMCDNNFcore$, a monomial $\alpha$ sampled at $q'$ is checked for membership during union computation (\ref{equation:top_level_query}) against the nodes $q_1,\dots,q_k$. The computation of $\cache(q_i,\alpha)$ for all $i$ may trigger recursive computations which cumulated cost is at most $O(n)$ per $+$ node, $O(1)$ per $\times$ node, $O(n)$ per block leaf, $O(1)$ per variable node, and $O(1)$ per edge below $q_1,\dots,q_k$, hence a cost in $O(E + nN) = O(N^2)$. Summed over all sampled monomials and given that a run of $\approxMCDNNFcore$ never keeps more than $O(\theta)$ monomials, we get that the overall costs of membership queries is 
$$
O(\theta N^2).
$$ 

\section{Analysis}\label{sec:analysis}

This section is devoted to the analysis of $\approxMCDNNF$. Throughout the analysis, $\calP$ is a multilinear and homogeneous $(+,\times)$ program of degree $n$, possibly with block leaves (Section~\ref{sec:extension}), in which no $+$ node has a $+$ node child, and the parameters are set as in $\approxMCDNNF$: $0 < \varepsilon \leq 1$, $\kappa = \varepsilon/2$, $n_s \geq 18/\kappa^2$, $n_t \geq 5\ln(16|\calP|)$ and $\theta \geq 256(1+\kappa)\,n\,n_sn_t|\calP|$. For $q \in Q^{>0}$ we denote by $\Delta(q)$ the target interval
\[
	\Delta(q) := \frac{16n\,(1 \pm \kappa)}{|\supp(q)|}.
\]
This is where we want $p(q)$ to lies. Note that for $q \in Q^{> 0}$ we have $|\supp(q)| > 16n|\calP|^2 \geq 32n$, so the upper bound of $\Delta(q)$ is smaller than $1$, as it should be, since $p(q)$ is used as a probability. For $q \in Q^0$ this may not be the case, which is why the algorithm sets $p(q) = \min\big(1,\frac{16n}{|\supp(q)|}\big)$ deterministically. 

It is worth spelling out how block leaves fit this picture: a block leaf belongs to $Q^0$ by definition, its value $p(b_D) = \min\big(1,\frac{16n}{2^{|D|}}\big)$ is exact, and $S^r(b_D) = \reduce(\supp(b_D),p(b_D))$ is a proper Bernoulli sample of its support, drawn directly by exact sampleability. In other words, everything the analysis assumes of $Q^0$ nodes holds for block leaves with probability $1$.

\subsection{Probability Preliminaries}

Let $E \subseteq \Omega$ be an event and $X$ a random variable over the (finite) probability space $\Omega$. The conditional expectation $\Ex[X \mid E]$ is $\frac{\Ex[\mathbbm{1}_E X]}{\Pr[E]}$ if $\Pr[E] > 0$ and $0$ otherwise. For a sequence of random variables $\calF = (Y_1,\dots,Y_k)$ and $\omega \in \Omega$, let $\calF(\omega) = (Y_1(\omega),\dots,Y_k(\omega))$; then $\Ex[X \mid \calF]$ is the random variable that maps $\omega$ to $\Ex[X \mid \Omega_\omega]$, where $\Omega_\omega := \{\omega' : \calF(\omega') = \calF(\omega)\}$. A variable $X$ is \emph{fixed} by $\calF$ when $\calF(\omega_1) = \calF(\omega_2)$ implies $X(\omega_1) = X(\omega_2)$; intuitively, $X$ is obtainable by a deterministic computation over $Y_1,\dots,Y_k$.

\begin{fact}[Fixed variables rule]\label{fact:measurability}
Let $X, Y$ be random variables and $\calF$ be a sequence of random variables over $\Omega$. If $X$ is fixed by $\calF$, then $\Ex[X Y \mid \calF] = X\,\Ex[Y \mid \calF]$. In particular, $\Ex[X \mid \calF] = X$.
\end{fact}
\leanref[the continuous coin-space form \texttt{MixedCoinSpace.condCE\_forgetSet\_fixed\_rule} is what the analysis uses]{FinProb.condCE\_fixed\_rule}{ApproxDNNF/Probability/CondExpConstruction.lean}

\begin{fact}[Tower rule]\label{fact:tower_rule}
Let $\calF_1 \subseteq \calF_2$ be sequences of random variables over $\Omega$ and let $X$ be a random variable. Then $\Ex[\Ex[X \mid \calF_2] \mid \calF_1] = \Ex[X \mid \calF_1]$, and thus $\Ex[\Ex[X \mid \calF_2]] = \Ex[X]$.
\end{fact}
\leanref[continuous form \texttt{MixedCoinSpace.condCE\_forgetSet\_tower} carries a bounded-measurability hypothesis, vacuous in the finite model and discharged at every use site]{FinProb.condCE\_tower}{ApproxDNNF/Probability/CondExpConstruction.lean}

The following tail bound replaces the standard Chernoff bound in the median-of-means analysis; it does not require the events to be independent, only that the probability of joint occurrences decays geometrically.

\begin{proposition}[Intersection tail bound]\label{prop:chernoff_intersections}
For $B \geq 1$ and $0 \leq p \leq 1/2$, if the events $E_1,\dots,E_B$ satisfy $\Pr[\bigcap_{b\in S}E_b]\le p^{|S|}$ for all $S\subseteq[B]$, then $\Pr[\sum_{b \in [B]} \mathbbm{1}_{E_b}\geq B/2] \le (4p)^{B/2}$.
\end{proposition}
\leanref{ProbSpace.intersection\_tail\_bound\_paper}{ApproxDNNF/Probability/IntersectionTailBound.lean}
\begin{proof}
Let $X = \sum_{b \in [B]} \mathbbm{1}_{E_b}$ and $k = \lceil B/2\rceil$. If $X \geq B/2$, then $\binom{X}{k} \geq 1$, so $\Pr[X \geq B/2] \leq \Ex[\binom{X}{k}] = \sum_{S\subseteq[B], |S|=k}\Pr[\bigcap_{b\in S}E_b] \leq \binom{B}{k}p^k \leq 2^B p^{B/2} = (4p)^{B/2}$.
\end{proof}

\subsection{The Uninterrupted Algorithm}

Recall that $\approxMCDNNFcore$ denotes one iteration of the body of the outer loop of $\approxMCDNNF$, i.e., Lines~\ref{line:core_start}--\ref{line:final_estimate} of Algorithm~\ref{algorithm:counter}. We denote by $\approxMCDNNFcore_u$ the variant of $\approxMCDNNFcore$ \emph{without} the terminating condition of Line~\ref{line:interrupt}, so $\approxMCDNNFcore_u$ keeps running even when the sample sets grow large. We write $ \Au$ (resp. $\Aa$) for $\approxMCDNNFcore_u$ (resp. $\approxMCDNNFcore$) run on $\calP$ with the parameters above. There are two \emph{bad events} that can occur in $\approxMCDNNFcore_u$: $\calE_e$, some estimate $p(q)$ lies outside the target interval $\Delta(q)$; and $\calE_s$, the total number of sampled monomials exceeds the budget $\theta$.
\begin{equation}\label{eq:bad_events}
\calE_e := \bigcup_{q \in Q^{>0}} p(q) \not\in \Delta(q), \qquad
\calE_s := \sum_{r \in [\nsnt]}\sum_{q \in Q}|S^r(q)| \geq \theta
\end{equation}

The interrupted algorithm  $ \Au$ keeps running normally when $\calE_s$ occurs, but this event is relevant in the following sense: conditioned on $\calE_s$ not happening, $ \Au$ and $\Aa$ behave identically so, if we can bound $\Pr_{ \Au}[\calE_s]$ and $\Pr_{ \Au}[\calE_e]$ then we will be able to say something about the final estimate of $|\supp(\calP)|$ in $\Aa$, and not just in $ \Au$ (Lemma~\ref{lemma:proba_est_in_A}). Note that $\calE_e$ is defined for $q \in Q^{> 0}$ only since nodes in $Q^0$ have their $p(q)$ deterministically set to the correct value.  Our task will be to prove the next two lemmas, stating that the bad events are unlikely in $ \Au$.

\begin{lemma}\label{lemma:proba_p(q)}
In $ \Au$, the probability of $\calE_e$ is at most $1/16$.
\end{lemma}
\leanref[the union bound over $Q^{>0} = \texttt{highNodes}$ at the self-estimating algorithm]{dnnf\_proba\_p\_real}{ApproxDNNF/Analysis/Capstone/DNNFSpirited.lean}

\begin{lemma}\label{lemma:proba_S(q)}
In $ \Au$, the probability of $\calE_s$ is at most $1/8$.
\end{lemma}
\leanref[for the self-estimating algorithm the mean bound $p(q)|\supp(q)|\le(1+\kappa)16n$ holds only on the estimate-accuracy good event, so it is re-established there (\texttt{dnnf\_probaS\_spirited}); the oracle half (\texttt{dnnf\_hS}) needs none]{probaS\_bound}{ApproxDNNF/Analysis/Capstone/MainTheorem.lean}

\begin{lemma}\label{lemma:proba_est_in_A}
In $\calA$ computing $\mathsf{est}_j$, the probability that $\mathsf{est}_j \notin (1 \pm \varepsilon) |\supp(\calP)|$ is at most $1/4$.
\end{lemma}
\begin{proof}
Let $o$ be the root of $\calP$. If $o \in Q^0$ then $\Aa$ returns the exact value $|\supp(o)|$ (Line~\ref{line:exact_root}) and there is nothing to prove, so assume $o \in Q^{>0}$. Interrupted iterations, so iterations of $\Aa$  when $\calE_s$ occur, leave $\mathsf{est}_j = 0 \notin (1\pm\varepsilon)|\supp(\calP)|$, so
	\begin{align*}
		\Pr_\Aa\left[\mathsf{est}_j \not\in (1 \pm \varepsilon)|\supp(\calP)|\right]
		&\leq \Pr_{ \Au}\left[\calE_s\right]+ \Pr_{ \Au}\left[
		\mathsf{est}_j \not\in (1 \pm \varepsilon)|\supp(\calP)|
		\right]
	\end{align*}
	If $p(o) \in \Delta(o)$, then $\mathsf{est}_j = \frac{16n}{p(o)} \in \frac{|\supp(o)|}{1 \pm \kappa} \subseteq (1\pm\varepsilon)|\supp(o)|$, using $\kappa = \varepsilon/2$ and $\varepsilon \leq 1$ (indeed $\frac{1}{1-\kappa} \leq 1 + 2\kappa = 1 + \varepsilon$ and $\frac{1}{1+\kappa} \geq 1 - \kappa \geq 1 - \varepsilon$). Hence, by Lemmas~\ref{lemma:proba_p(q)} and~\ref{lemma:proba_S(q)},
	\[
	\Pr_\Aa\left[\mathsf{est}_j \not\in (1 \pm \varepsilon)|\supp(\calP)|\right]
	\leq \Pr_{ \Au}\left[\calE_s\right]  + \Pr_{ \Au}\left[\calE_e\right] 
	 \leq \frac{1}{8} + \frac{1}{16} \leq \frac{1}{4}.
	\]
\end{proof}

The probability $1/4$ is decreased to any $\delta > 0$ by the median technique, giving the main result.

\mainResult*
\begin{proof}
Let $\mathsf{est}_1,\dots,\mathsf{est}_m$ be the estimates computed by the $m = \lceil 8\ln(1/\delta) \rceil$ independent iterations of the outer loop of $\approxMCDNNF$. Let $X_j$ be the indicator variable of the event $\mathsf{est}_j \not\in (1\pm \varepsilon)|\supp(\calP)|$ and let $ X = X_1 + \dots + X_m$. By Lemma~\ref{lemma:proba_est_in_A}, $\Ex[X] \leq m/4$, and the $X_j$ are independent, so by Hoeffding's bound
	\begin{align*}
	\Pr\Big[\median(\mathsf{est}_1,\dots,\mathsf{est}_m) \not\in (1 \pm \varepsilon)|\supp(\calP)|\Big] &\leq \Pr\left[X \geq \frac{m}{2}\right] \\
	&\leq \Pr\left[ X - \Ex[ X] \geq \frac{m}{4}\right] \\
	&\leq e^{-m/8} \leq \delta.
	\end{align*}
For the running time, we first claim that, implemented with the implicit cross product (Section~\ref{sec:implicit_cross_product}) and the caching scheme (Section~\ref{sec:caching}), $\approxMCDNNFcore$ (i.e., $\Aa$) runs in time 
$$
O(\theta|\calP|^2 + n^2|\calP|^3).
$$ 
The running time of  $\approxMCDNNF$ is $m$ times that; with $\theta = O(n\, n_sn_t|\calP|)$, $n_s = O(\varepsilon^{-2})$ and $n_t = O(\log|\calP|)$, this is
\begin{align*}
&O\big((\theta|\calP|^2 + n^2|\calP|^3) \log(1/\delta)\big) = O\big(n\,|\calP|^3 (\varepsilon^{-2}\log|\calP| + n) \log(1/\delta)\big).
\end{align*}
For the claimed running time of $\approxMCDNNFcore$, observe that the algorithm checks the total sample count after processing each node, so the number of live samples never exceeds $\theta$.
\begin{itemize}
\item[•] The preprocessing of the small-support nodes enumerates, for each node, at most $16n|\calP|^2 + 1$ monomials of size at most $n$, for a total of $O(n^2|\calP|^3)$.
\item[•] Block leaves are never enumerated, and drawing their sample sets costs expected $O(|D|\cdot 16n) = O(n^2)$ per set by exact sampleability, i.e., $O(n^2\nsnt|\calP|)$ in total, which is dominated by $O(\theta|\calP|)$. 
\item[•] The cost of all median-of-mean computations is in $O(n_sn_t|\calP|) = O(\theta|\calP|)$: for each node we have $n_t$ means of $n_s$ values and one median of $n_t$ values.
\item[•] The cost of all $\reduce$ operations to compute the sets $S^r(q)$, in calls to $\AndEstimateSample$ and in calls to $\OrEstimateSample$ is in $O(\theta)$. Indeed there are $O(\theta)$ samples during the run and each through only one these $\reduce$ operation. This is assuming implicit cross product is implemented for $\AndEstimateSample$ (see Section~\ref{sec:implicit_cross_product}).
\item[•] The cumulated cost of the computing the sets $\bar S^r(q,q_i)$ is $O(\theta |\calP|)$ since each of the $O(\theta)$ sampled monomial can be tested by the $\reduce$ operation of at most $|\calP|$ nodes (namely, the parents of the node for which the monomial has been sampled). Note that $\sum_r \sum_{(q,q_i)} |\bar S^r(q,q_i)|$ stays bounded by $O(\theta|\calP|)$ during the run.
\item[•] Assuming the cache allows us to a answer membership query in constant time, the cumulated cost of computing the sets $\widehat{S}^r(q)$ is $O(|\theta|\calP|^2)$ since, for each sample in some $\bar S^r(q,q_i)$, we may have to answer $O(|\calP|)$ membership queries.
\item[•] The cost of computing the cache during the run is $O(\theta |\calP|^2)$ for each sample $\alpha$ and node $q$, we may to get each $\cache(\hat q,\alpha_{\hat q})$ for each descendant of $\hat q$, which is essentially the cost of an evaluation of $\calP$ on $\alpha$.
\end{itemize}
Thus, the total cost of one run of $\approxMCDNNFcore$ is in $O(\theta|\calP|^2 + n^2|\calP|^3)$
\end{proof}

Now, we need to prove Lemma~\ref{lemma:proba_p(q)} and Lemma~\ref{lemma:proba_S(q)}. For that, we first move to a variant of $ \Au$.

\subsection{The Spirited Algorithm}\label{sec:spirited}

Following the analysis of the NFA counting algorithm of~\cite{nfa-tods}, we
introduce the algorithm $\As$, which follows $ \Au$ but is helped by an
omniscient benign spirit. In $\As$, when $\OrEstimateSample$ or
$\AndEstimateSample$ processes a node $q \in Q^{>0}$, the value
$\min(\rho(q),\hat\rho(q))$ is stored in a variable $\bar p(q)$ instead of
$p(q)$, and the spirit intervenes if $\bar p(q)$ is outside $\Delta(q)$. When
this happens, the spirit takes over and sets $p(q)$ to the value
$\frac{(1-\kappa)16n}{|\supp(q)|}$; otherwise $p(q) = \bar p(q)$. That is, the
assignment ``$p(q) = \min(\rho(q),\hat\rho(q))$'' of both procedures is
replaced in $\As$ by:
\begin{center}
	\fbox{\parbox{0.85\columnwidth}{ $\bar p(q) = \min(\rho(q),\hat\rho(q))$\\ \textbf{if}
    $\bar p(q) \not\in \Delta(q)$ \textbf{ then } $p(q) =
    \frac{(1-\kappa)16n}{|\supp(q)|}$\\ \textbf{ else } $p(q) = \bar p(q)$ \hfill
    $\triangleright$ \footnotesize spirit intervention \normalsize}}
\end{center}
The rest of the two procedures is unchanged; in particular the final sets are $S^r(q) = \reduce\big(\widehat{S}^r(q),\frac{p(q)}{\rho(q)}\big)$, computed with the (possibly spirit-corrected) value $p(q)$. Thus, in $\As$, the following invariant holds \emph{with probability $1$}:
\begin{equation}\label{eq:spirit_invariant}
		\begin{gathered}
	p(q) \in \Delta(q) \text{ for every } q \in Q^{>0} \,\,\text{ and }\,\,
	p(q) = \min\left(1,\tfrac{16n}{|\supp(q)|}\right) \text{ for every } q \in Q^{0}.
	\end{gathered}
\end{equation}

We first check that the spirit triggers no illegal arithmetic operation, i.e.,
that $\frac{p(q)}{\rho(q)} \leq 1$ holds even when the spirit increases the
value of $p(q)$. This follows from the next lemma, which will also be used
later in the analysis.

\begin{lemma}\label{lemma:rho_lower_bound}
In $\As$, for every $q \in Q^{>0}$, with probability $1$, $\rho(q) \;\geq\; \frac{(1-\kappa)16n}{|\supp(q)|}$. Consequently $\frac{p(q)}{\rho(q)} \leq 1$ holds in $\As$ with probability $1$.
\end{lemma}
\leanref[the artifact floors $\rho$ syntactically ($\rho^{\mathsf{s}} = \max(\cdot,(1-\kappa)\cdot\mathrm{pKeep})$), so the bound is immediate rather than by induction; the $\frac{p(q)}{\rho(q)}\le 1$ consequence is \texttt{nodeData\_p\_le\_rhoN}]{rho\_lower\_bound}{ApproxDNNF/Algorithm/CoinModel/DNNFEstimateArith.lean}
\begin{proof}
	By (\ref{eq:spirit_invariant}), every node $q'$ of $\calP$ verifies $p(q') \geq (1-\kappa)\min\big(1,\frac{16n}{|\supp(q')|}\big)$ with probability $1$: for $q' \in Q^{0}$ this holds with factor $1$ instead of $(1-\kappa)$, and for $q' \in Q^{>0}$ this is the lower end of $\Delta(q')$.

	Suppose $q = q_1 + \dots + q_k$ is a $+$ node, and say $\rho(q) = p(q_j)$.
	Then $\rho(q) \geq (1-\kappa)\min\big(1,\frac{16n}{|\supp(q_j)|}\big) \geq
	\frac{(1-\kappa)16n}{|\supp(q)|}$, where the last inequality uses
	$|\supp(q_j)| \leq |\supp(q)|$ and $\frac{(1-\kappa)16n}{|\supp(q)|} \leq
	1$.

	Suppose $q = q_1 \times q_2$ is a $\times$ node, so $\rho(q) =
	p(q_1)p(q_2)$ and $|\supp(q)| = |\supp(q_1)|\cdot|\supp(q_2)|$ by
	multilinearity. If $p(q_1) = p(q_2) = 1$ then $\rho(q) = 1$ and we are
	done. If exactly one of them is $1$, say $p(q_1) = 1$ (so $|\supp(q_1)|
	\leq 16n$), then $\rho(q) = p(q_2) \geq \frac{(1-\kappa)16n}{|\supp(q_2)|}
	\geq \frac{(1-\kappa)16n}{|\supp(q)|}$. If both are smaller than $1$, then
	\begin{align*}
		\rho(q) &\geq \frac{(1-\kappa)^2(16n)^2}{|\supp(q_1)|\cdot|\supp(q_2)|} = \frac{(1-\kappa)16n}{|\supp(q)|}\cdot (1-\kappa)16n 
		\geq \frac{(1-\kappa)16n}{|\supp(q)|},
	\end{align*}
	using $(1-\kappa)16n \geq 8n \geq 1$ (recall $\kappa \leq 1/2$).

	For the second claim: if the spirit does not intervene, $p(q) = \bar p(q)
	\leq \rho(q)$ by construction; if it intervenes, $p(q) =
	\frac{(1-\kappa)16n}{|\supp(q)|} \leq \rho(q)$ by the first claim.
\end{proof}

We now relate the bad event $\calE_e$ (\ref{eq:bad_events}) in $ \Au$ to spirit interventions in $\As$. Consider the nodes of $\calP$ in the order
  they are processed by the algorithm. If the bad event $\calE_e$ occurs, then there is
  an \emph{earliest} node $q$ for which $p(q)$ goes outside the target
  interval $\Delta(q)$. This node is in $Q^{>0}$, since for $q' \in Q^0$ the value $p(q')$
  is set deterministically to its exact target. Thus
\begin{align*}
	\Pr_{ \Au}\left[\calE_e\right] & =
	\sum_{q \in Q^{> 0}}
	\Pr_{ \Au}\left[
		p(q) \not\in \Delta(q)
		\text{ and } \forall q' \lhd q,\, p(q') \in \Delta'(q')
		\right],
\end{align*}
where $q' \lhd q$ means that $q'$ is processed before $q$, and $\Delta'(q')$ denotes $\Delta(q')$ for $q' \in Q^{>0}$ and the singleton $\{\min(1,\frac{16n}{|\supp(q')|})\}$ for $q' \in Q^0$.

For a fixed input, $ \Au$ and $\As$ the number of possible executions is finite. Formally, an execution of $ \Au$ or $\As$ is a value assignment to all the algorithm variables, and a partial execution is a partial assignment. A \emph{$q$-prefix execution} $\omega$ is a partial execution that assigns exactly all variables for the nodes processed up to and including $q$; its probability is the product of the probabilities of the outcomes of the individual coin tosses of the $\reduce$ operations (on monomials) done for those nodes, reading the values of $p(\cdot)$ from $\omega$.

Let $\Omega_u(q)$ be the set of $q$-prefix executions of $ \Au$ satisfying
$[p(q) \not\in \Delta(q)$ and $\forall q' \lhd q$, $p(q') \in \Delta'(q')]$,
and let $\Omega^{\mathsf{s}}_u(q)$ be the set of $q$-prefix executions of $\As$
satisfying $[\bar p(q) \not\in \Delta(q)$ and $\forall q' \lhd q$, $p(q') =
\bar p(q')]$. In words, $\Omega^{\mathsf{s}}_u(q)$ is the event that the spirit
intervenes for the first time at node $q$. While the spirit does not intervene,
$\As$ and $\Aa^*$ behave identically, so every $\omega \in \Omega_u(q)$ is
also in $\Omega^{\mathsf{s}}_u(q)$ and vice versa; moreover the probabilities of
$\omega$ under the two algorithms are equal, since the same coin tosses
with the same biases are used by both. Hence
\begin{align*}
	&\Pr_{ \Au}\Big[
		p(q) \not\in \Delta(q) \text{ and } \forall q' \lhd q,\, p(q') \in \Delta'(q')
	\Big] \\ & = \Pr_{\As}\Big[
		\bar p(q) \not\in \Delta(q)  \text{ and } \forall q' \lhd q,\, \bar p(q') = p(q')
	\Big]                     \\  & \leq \Pr_{\As}\left[
		   \bar p(q) \not\in \Delta(q)\right],
\end{align*}
and therefore
\begin{align}\label{eq:from_A_to_As}
	\Pr_{ \Au}\left[\calE_e\right] \leq
	\sum_{q \in Q^{> 0}}
	\Pr_{\As}\left[
		\bar p(q) \not\in \Delta(q)
		\right].
\end{align}
Thus, to prove Lemma~\ref{lemma:proba_p(q)}, i.e., that $\Pr_{ \Au}\left[\calE_e\right] \leq 1/16$, our analysis will take place entirely in the spirited algorithm $\As$, where the invariant (\ref{eq:spirit_invariant}) is available.

\subsection{Conditional Expectation Descent}\label{sec:environment}

We work with the probability space $\Omega$ of executions of $\As$. The
probability $\Pr[E]$ of an event $E \subseteq \Omega$ equals
$\Ex[\mathbbm{1}_E]$. As explained in Section~\ref{sec:algorithm}, the
intuitive statement ``$\Pr[\alpha \in S^r(q)] = p(q)$'' is not mathematically
sound; its rigorous counterpart, which we will prove and use, is
\begin{align}\label{eq:rigorous_probability_through_expectation}
	\Ex\left[p(q)^{-1}\, \mathbbm{1}_{\alpha \in S^r(q)}\right] = 1.
\end{align}
We will thus mostly manipulate conditional expectations. For every node $q \in Q^0$ we set, for the purpose of the analysis, $\widehat{S}^r(q) := \supp(q)$ and $\rho(q) := 1$, so that $S^r(q) = \reduce\big(\widehat{S}^r(q),\frac{p(q)}{\rho(q)}\big)$   holds for all nodes of $\calP$, exactly as for the nodes of $Q^{>0}$.

	$\As$ processes the nodes in height order, but the variables computed for a node $q$ depend only on the variables of the descendants of $q$ and on fresh coin tosses. Consequently, the joint distribution of all algorithm variables is the same as if the nodes were processed layer by layer in \emph{effective-height} order: first all of $Q^0$, then all of $Q^1$, and so on. We adopt this layered view for the analysis. Let $d$ be the maximum effective height in $\calP$. For $0 < i \leq d$:
\begin{itemize}\item[•] $\calF_i$ is the sequence of all variables of $\As$ defined for the nodes in $Q^{<i}$ (all $p(q')$, $\bar p(q')$, $\rho(q')$, $\widehat{S}^r(q')$ and $S^r(q')$ with $q' \in Q^{<i}$, $r \in [\nsnt]$);
                                                                                                                                                                                                          \item[•] $\hat\calF_i$ is the sequence $\calF_i$ extended with the sets $\widehat{S}^r(q)$ for every $r \in [\nsnt]$ and every $q \in Q^i$.
\end{itemize}
We define $\calF_0$ as the empty sequence and $\hat\calF_0$ as the sequence of the (deterministic) sets $\widehat{S}^r(q) = \supp(q)$, $q \in Q^0$. We will use the following inclusions in tower rules (Fact~\ref{fact:tower_rule}):
$$
\calF_i \subset \hat\calF_i \subset \calF_{i+1}.
$$ 

\paragraph{Atoms.} For $q \in \calP$, $r \in [\nsnt]$ and $\alpha \in
                   \supp(q)$, we define the \emph{atoms}
\[
	A_r(\alpha,q) := p(q)^{-1}\,\mathbbm{1}_{\alpha \in S^r(q)}
	\quad \text{ and } \quad
	\hat A_r(\alpha,q) := \rho(q)^{-1}\,\mathbbm{1}_{\alpha \in \widehat{S}^r(q)}.
\]
Our first goal in this section is to show that, in $\Au$ and $\As$, both $\Ex[A_r(\alpha,q)]$ and $\Ex[\hat A_r(\alpha,q)]$ are $1$, as stated in (\ref{eq:rigorous_probability_through_expectation}). This is proved in Lemma~\ref{lemma:atoms_have_expectation_one}. For nodes with $|\supp(q)| \leq 16n$, the claim holds trivially since, deterministically, $p(q) = \rho(q) = 1$ and $S^r(q) = \widehat{S}^r(q) = \supp(q)$, so $A_r(\alpha,q) = \hat A_r(\alpha,q) = 1$ deterministically. Recall that $V$ denotes the set of nodes with $|\supp(q)| > 16n$; only the atoms of $V$-nodes carry randomness. For those, we prove that the expectation is $1$ using a descent method along the sampling tree $\stree(\alpha,q)$.

\paragraph{Aggregates.} Aggregates are specific products of atoms. Recall from Section~\ref{sec:sampling_trees} the sampling tree $\stree(\alpha,q)$ and, for $q \in Q^i$ and $0 \leq j \leq i$, the cut $\cut_j(\alpha,q)$: the antichain of maximal nodes of $\stree(\alpha,q)$ of effective height at most $j$. For $\hat q \in \stree(\alpha,q)$ we write $\alpha_{\hat q}$ for the restriction of $\alpha$ to $\var(\hat q)$. We define the \emph{level-$j$ aggregates}: for $q \in Q^i$, $\alpha \in \supp(q)$, $r \in [\nsnt]$ and $0 \leq j \leq i$,
\begin{align*}
	A_r(\alpha,q,j)      &:= \prod_{\hat q \in \cut_j(\alpha,q)} A_r(\alpha_{\hat q},\hat q) \quad \text{ and } \\
	\hat A_r(\alpha,q,j) &:= \prod_{\substack{\hat q \in \cut_j(\alpha,q) \\ \eh(q) = j}} \hat A_r(\alpha_{\hat q},\hat q) \;\times\; \prod_{\substack{\hat q \in \cut_j(\alpha,q) \\ \eh(q) < j}} A_r(\alpha_{\hat q},\hat q).
\end{align*}
For $j = i$ we have $\cut_i(\alpha,q) = \{q\}$, so $A_r(\alpha,q,i) = A_r(\alpha,q)$ and $\hat A_r(\alpha,q,i) = \hat A_r(\alpha,q)$. Note that $A_r(\alpha,q,j)$ is fixed by $\calF_{j+1}$, and $\hat A_r(\alpha,q,j)$ is fixed by $\hat\calF_j$.

\paragraph{The descent method.} The basic mechanism of the analysis is the descent of the expectation: taking one conditional expectation step transforms a level-$j$ aggregate into a level-$(j-1)$ aggregate.

\begin{lemma}\label{lemma:singleton_descent}
	Let $q \in Q^i$, $\alpha \in \supp(q)$, $r \in [\nsnt]$ and $0 < j \leq i$. In both $\Au$ and $\As$,
	\begin{align*}
		\Ex[A_r(\alpha,q,j) \mid \hat\calF_j] &= \hat A_r(\alpha,q,j) \quad \text{and} \\
		\Ex[\hat A_r(\alpha,q,j) \mid \calF_j] &= A_r(\alpha,q,j-1).
		\end{align*}
\end{lemma}
\leanref[the two directions are split as \texttt{cond\_Alay}/\texttt{cond\_AlayHat}, each an a.e.\ identity over the continuous coin space, proved generically and instantiated at both the oracle and self-estimating samplers]{cond\_Alay}{ApproxDNNF/Analysis/SecondMoment/CondAlay.lean}
\begin{proof} Let $C = \cut_j(\alpha,q)                    \cap  Q^j$. \emph{First identity.}  We first move out the atoms fixed by $\hat\calF_j$.
\begin{align*}
	\Ex[A_r(\alpha,q,j) \mid \hat\calF_j] = \Ex\Big[\prod_{\hat q \in C} A_r(\alpha_{\hat q},\hat q) \;\Big|\; \hat\calF_j \Big] \;\times\; \prod_{\substack{\hat q \in \cut_j(\alpha,q) \\ \eh(q) < j}} A_r(\alpha_{\hat q},\hat q).
\end{align*} 
For each $\hat q \in C$, we have $\alpha_{\hat q} \in S^r(\hat q)$ if and only if $\alpha_{\hat q}$ survives $\reduce\big(\widehat{S}^r(\hat q),\frac{p(\hat q)}{\rho(\hat q)}\big)$. The variables $\widehat{S}^r(\hat q)$, $\rho(\hat q)$ and $p(\hat q)$ are fixed by $\hat\calF_j$, so conditioned on $\hat\calF_j$ the expectation averages only over the coin tosses of these $\reduce$ operations, which are mutually independent across the (finitely many) nodes of $C$ and monomials. Hence
	\begin{align*}
		\Ex\Big[\prod_{\hat q \in C} A_r(\alpha_{\hat q},\hat q) \;\Big|\; \hat\calF_j\Big]
		&= \prod_{\hat q \in C} \frac{\Ex[\mathbbm{1}_{\alpha_{\hat q} \in S^r(\hat q)} \mid \hat\calF_j]}{p(\hat q)} \\
		&= \prod_{\hat q \in C} \frac{\mathbbm{1}_{\alpha_{\hat q} \in \widehat S^r(\hat q)}}{\rho(\hat q)} \\
		&= \prod_{\hat q \in C}\hat A_r(\alpha_{\hat q},\hat q).
	\end{align*}

	\emph{Second identity.} Again, the atoms for $\hat q \in \cut_j(\alpha,q)\cap Q^{<j}$ are fixed by $\calF_j$. Consider $\hat q \in C$.
	\begin{itemize}[leftmargin=*]
	\item[•] If $\hat q$ is a $+$ node, let $c$ be the child of $\hat q$ in $\stree(\alpha_{\hat q},\hat q)$. By the union step, $\alpha_{\hat q} \in \widehat{S}^r(\hat q)$ if and only if $\alpha_{\hat q} \in \reduce\big(S^r(c),\frac{\rho(\hat q)}{p(c)}\big)$. Since $S^r(c)$, $p(c)$ and $\rho(\hat q)$ are fixed by $\calF_j$,
			\[
				\Ex[\hat A_r(\alpha_{\hat q},\hat q) \mid \calF_j] = \frac{1}{\rho(\hat q)}\cdot\frac{\rho(\hat q)}{p(c)}\,\mathbbm{1}_{\alpha_{\hat q} \in S^r(c)} = A_r(\alpha_{\hat q},c) = A_r(\alpha_{c},c).
			\]
		\item[•] If $\hat q$ is a $\times$ node $\hat q_1\times\hat q_2$,  then $\alpha_{\hat q} = \alpha_{\hat q_1}\alpha_{\hat q_2}$ and we
have, deterministically,
\begin{align*}
\hat A_r(\alpha_{\hat q},\hat q) = \frac{\mathbbm{1}_{\alpha_{\hat q_1} \in S^r(\hat q_1)}\cdot\mathbbm{1}_{\alpha_{\hat q_2} \in S^r(\hat q_2)}}{p(\hat q_1)\,p(\hat q_2)} = A_r(\alpha_{\hat q_1},\hat q_1) A_r(\alpha_{\hat q_2},\hat q_2),
\end{align*}
which is fixed by $\calF_j$, so $\Ex[\hat A_r(\alpha_{\hat q},\hat q) \mid \calF_j] = A_r(\alpha_{\hat q_1},\hat q_1) A_r(\alpha_{\hat q_2},\hat q_2)$.
	\end{itemize}
	The coins of the $\reduce$ operations involved are independent across the nodes of $C$ conditioned on $\calF_j$, so the conditional expectation of the product is the product of the conditional expectations. Collecting the resulting factors --- $A_r(\alpha_{c},c)$ for $+$ nodes, $A_r(\alpha_{\hat q_1},\hat q_1)A_r(\alpha_{\hat q_2},\hat q_2)$ for $\times$ nodes, and the untouched factors for nodes of $Q^{<j}$ --- yields exactly the product of atoms over the antichain obtained from $\cut_j(\alpha,q)$ by replacing every node of effective height $j$ by its children in $\stree(\alpha,q)$. That antichain is $\cut_{j-1}(\alpha,q)$, so the product is $A_r(\alpha,q,j-1)$.
\end{proof}

\begin{lemma}\label{lemma:atoms_have_expectation_one}
	For every $q \in \calP$, $r \in [\nsnt]$ and $\alpha \in \supp(q)$, in both $\Au$ and $\As$,
	\[
		\Ex[A_r(\alpha,q)] = \Ex[\hat A_r(\alpha,q)] = 1 .
	\]
	More generally $\Ex[A_r(\alpha,q,j)] = \Ex[\hat A_r(\alpha,q,j)] = 1$ for
	all $0 \leq j \leq i$.
\end{lemma}
\leanref[the $A$-half is \texttt{atoms\_have\_expected\_value\_one} (well-founded induction), lifted to every layer by \texttt{Ex\_Alay\_eq\_one}; the $\hat A$-half has no standalone lemma (derived via \texttt{cond\_AlayHat} + tower). ``In both'' = two instances of the abstract \texttt{Analysis}]{Analysis.atoms\_have\_expected\_value\_one}{ApproxDNNF/Algorithm/Interface/Model.lean}
\begin{proof}
	By downward induction on $j$ using Lemma~\ref{lemma:singleton_descent} and the tower rule:
	\begin{align*}
		\Ex[A_r(\alpha,q,j)] &= \Ex[\Ex[A_r(\alpha,q,j) \mid \hat\calF_j]] = \Ex[\hat A_r(\alpha,q,j)] \\
		&= \Ex[\Ex[\hat A_r(\alpha,q,j) \mid \calF_j]] = \Ex[A_r(\alpha,q,j-1)].
	\end{align*}
	It remains to compute $\Ex[A_r(\alpha,q,0)]$. The cut $\cut_0(\alpha,q)$
	consists of nodes $\hat q \in Q^0$. For those with $|\supp(\hat q)| \leq
	16n$ the atom is constantly $1$. For those with $|\supp(\hat q)| > 16n$,
	the value $p(\hat q) = \frac{16n}{|\supp(\hat q)|}$ is \emph{deterministic}
	and $S^r(\hat q) = \reduce(\supp(\hat q),p(\hat q))$, so
	$\Ex[A_r(\alpha_{\hat q},\hat q)] = 1$; moreover the $\reduce$ coins are
	independent across distinct nodes and distinct monomials, so the
	expectation of the product over the cut is the product of expectations,
	which is $1$. The same argument applies to $\hat A$.
\end{proof}

Lemma~\ref{lemma:atoms_have_expectation_one} formalizes
(\ref{eq:rigorous_probability_through_expectation}). A first consequence is
that the block means computed by the algorithm are unbiased: for $q \in Q^{>0}$
and a block $b \in [n_t]$, writing $R_b := \{(b-1)n_s + 1,\dots,b\,n_s\}$,
\begin{equation}\label{eq:block_mean_unbiased}
	\begin{split}
	Y_{b}(q) &= \frac{1}{n_s\,\rho(q)}\sum_{r \in R_b}|\widehat{S}^r(q)| \\
	&= \frac{1}{n_s}\sum_{r \in R_b}\sum_{\alpha \in \supp(q)}\hat A_r(\alpha,q)
	\quad\text{with}\quad
	\Ex[Y_{b}(q)] = |\supp(q)|.
	\end{split}
\end{equation}

\subsection{All Estimates Are Tight: Proof of Lemma~\ref{lemma:proba_p(q)}}

By the reduction (\ref{eq:from_A_to_As}) to the spirited algorithm, it suffices to establish, for every $q \in Q^{>0}$,
\begin{align}\label{eq:bound_p_bar}
\Pr_{\As}\left[ \bar p(q) \not\in \Delta(q)\right] \leq \frac{1}{16|\calP|},
\end{align}
since then $\Pr_{\Au}[\bigcup_{q} p(q) \notin \Delta(q)] \leq \sum_{q \in Q^{>0}} \frac{1}{16|\calP|} \leq \frac{1}{16}$. Since $\bar p(q)=\min(\rho(q),\hat\rho(q))$, the following lemma reduces (\ref{eq:bound_p_bar}) to the corresponding bound for $\hat\rho(q)$.

\begin{lemma}\label{lemma:hat_rho_is_enough}
In $\As$, if $\hat \rho(q) \in \Delta(q)$ then $\bar p(q) \in \Delta(q)$.
\end{lemma}
\leanref[the $\rho(q) \geq (1-\kappa)16n/|\supp(q)|$ half is delivered by the spirit floor, so no predecessor-concentration hypothesis is needed]{pS\_inBand\_of\_med}{ApproxDNNF/Analysis/Capstone/DNNFSpirited.lean}
\begin{proof}
If $\bar p(q) = \hat\rho(q)$ the claim is trivial. Otherwise $\bar p(q) = \rho(q) \leq \hat\rho(q) \leq \frac{(1+\kappa)16n}{|\supp(q)|}$, and $\rho(q) \geq \frac{(1-\kappa)16n}{|\supp(q)|}$ by Lemma~\ref{lemma:rho_lower_bound}.
\end{proof}

Recall from (\ref{eq:block_mean_unbiased}) the block means $Y_{1}(q),\dots,Y_{n_t}(q)$, each with expected value $|\supp(q)|$, and that $\hat\rho(q) = 16n \cdot \median(Y_{1}(q),\dots,Y_{n_t}(q))^{-1}$. Writing $\frac{|\supp(q)|}{1\pm\kappa}$ for the interval $\big[\frac{|\supp(q)|}{1 + \kappa},\frac{|\supp(q)|}{1 - \kappa}\big]$, we have
\begin{align}\label{eq:rho_hat_to_median}
\Pr_{\As}\left[ \hat\rho(q) \not\in \Delta(q)\right] = \Pr_{\As}\left[\median(Y_{1}(q),\dots,Y_{n_t}(q)) \not\in \tfrac{|\supp(q)|}{1\pm\kappa}\right].
\end{align}
The standard median-of-means argument would now apply a Chernoff bound over the blocks; but the blocks are \emph{not} independent (they share the variables of $\calF_i$). We therefore use the intersection tail bound (Proposition~\ref{prop:chernoff_intersections}), which only requires an upper bound on the probability that several blocks deviate \emph{simultaneously}.

Call the block $b$ \emph{failing} when $Y_{b}(q) \not\in \frac{|\supp(q)|}{1\pm\kappa}$ and \emph{loose} when $|Y_{b}(q) - |\supp(q)|| \geq \frac{\kappa}{2}|\supp(q)|$. Since $0 < \kappa \leq 1/2$, we have $(1 \pm \frac{\kappa}{2})|\supp(q)| \subseteq \frac{|\supp(q)|}{1\pm\kappa}$, so failing blocks are loose. The median is outside $\frac{|\supp(q)|}{1\pm\kappa}$ only if at least $n_t/2$ blocks are failing, hence only if at least $n_t/2$ blocks are loose:
\begin{align}\label{eq:median_to_loose}
\Pr_{\As}\left[\median(Y_{1}(q),\dots,Y_{n_t}(q)) \not\in \tfrac{|\supp(q)|}{1\pm\kappa}\right] \leq \Pr_{\As}\left[\sum_{b \in [n_t]}\mathbbm{1}_{
\left|Y_{b}(q) - |\supp(q)|\right| \geq \tfrac{\kappa}{2} |\supp(q)|} \geq \frac{n_t}{2} \right].
\end{align}
The technical core of the paper is the following bound on joint deviations, proved in Section~\ref{sec:bound_proba_AND_event}.

\begin{restatable}{lemma}{boundProbaANDEvent}\label{lemma:bound_proba_AND_event}
Let $q \in Q^{>0}$ and $F \subseteq [n_t]$. In $\As$,
\[
\Pr_{\As}\left[ \bigcap_{b \in F}
\left|Y_{b}(q) - |\supp(q)|\right| \geq \tfrac{\kappa}{2} |\supp(q)| \right]
\leq \left(\frac{3}{\kappa^2 n_s}\right)^{|F|} \leq \frac{1}{6^{|F|}}.
\]
\end{restatable}
\leanref[abstract $K^{|F|}/a^{2|F|}$ form is \texttt{bound\_proba\_AND\_event\_le}; the concrete per-$(q,S)$ $(1/6)^{|F|}$ is \texttt{dnnf\_AND\_family\_complete}, discharged at the self-estimating instance by \texttt{spiritedAND\_holds}, with the full-antichain base constant $\tfrac34$ ($e^{1/2}$, $n_s=\lceil 18/\kappa^2\rceil$) matching the paper]{bound\_proba\_AND\_event\_le}{ApproxDNNF/Analysis/SecondMoment/Descent.lean}

Equipped with Lemma~\ref{lemma:bound_proba_AND_event}, we apply Proposition~\ref{prop:chernoff_intersections} with $p = 1/6$ to the events $|Y_{b}(q)-|\supp(q)||\geq \frac{\kappa}{2} |\supp(q)|$, and get
\begin{align*}
\Pr_{\As}\left[\sum_{b \in [n_t]}\mathbbm{1}_{
\left|Y_{b}(q) - |\supp(q)|\right| \geq \tfrac{\kappa}{2} |\supp(q)|} \geq \frac{n_t}{2} \right] 
\leq \left(\frac{4}{6}\right)^{n_t/2} \leq e^{-n_t\ln(3/2)/2} \leq \frac{1}{16|\calP|},
\end{align*}
where the last inequality uses $n_t \geq 5\ln(16|\calP|)$ and $\frac{5}{2}\ln(3/2) > 1$. Combining with (\ref{eq:rho_hat_to_median}), (\ref{eq:median_to_loose}) and Lemma~\ref{lemma:hat_rho_is_enough} establishes (\ref{eq:bound_p_bar}) and finishes the proof of Lemma~\ref{lemma:proba_p(q)}.

\subsection{Bounding Joint Block Deviations: Proof of Lemma~\ref{lemma:bound_proba_AND_event}}\label{sec:bound_proba_AND_event}

We fix $q \in Q^i$, $i > 0$, and abbreviate $L := |\supp(q)|$. Recall the blocks $R_b = \{(b-1)n_s+1,\dots,b\,n_s\}$. Markov's inequality applied to the product of the squared deviations gives
\begin{align}\label{eq:markov_product}
\Pr\left[\bigcap_{b \in F} \left|Y_{b}(q) - L\right| \geq \tfrac{\kappa}{2}L\right]
&\leq
\Pr\left[\prod_{b \in F} (Y_{b}(q) - L)^2\geq \left(\tfrac{\kappa}{2}L\right)^{2|F|}\right] \notag \\
&\leq
\left(\tfrac{2}{\kappa L}\right)^{2|F|}\,\Ex\left[\prod_{b \in F} (Y_{b}(q) - L)^2\right]
\end{align}
The rest of the proof bounds this expectation by $\big(\frac{3L^2}{4 n_s}\big)^{|F|}$, which yields the lemma since $\frac{4}{\kappa^2L^2}\cdot\frac{3L^2}{4n_s} = \frac{3}{\kappa^2n_s} \leq \frac{3}{18} = \frac{1}{6}$ for $n_s \geq 18/\kappa^2$.

\paragraph{Decomposition into aggregates.} Using (\ref{eq:block_mean_unbiased}) and the notation $\hat B_r(\alpha,j) := \hat A_r(\alpha,q,j) - 1$ and $B_r(\alpha,j) := A_r(\alpha,q,j) - 1$, we have $n_s (Y_{b}(b) - L) = \sum_{r \in R_b}\sum_{\alpha \in \supp(q)} \hat B_r(\alpha,i)$, hence
\begin{align}\label{eq:square_decomposition}
n_s^2 (Y_b(q) - L)^2
={}&
\sum_{\mathclap{\substack{r \in R_b \\ (\alpha,\beta) \in \supp(q)^2}}}\;
\left(\hat{A}_{r}(\alpha,q,i)\hat{A}_{r}(\beta,q,i)
- \hat{A}_{r}(\beta,q,i)\right) \notag \\
&+
\sum_{\mathclap{\substack{r_1\neq r_2 \in R_b^2 \\ (\alpha,\beta) \in \supp(q)^2}}}\hat{B}_{r_1}(\alpha,i)\hat{B}_{r_2}(\beta,i) 
-
\sum_{\mathclap{\substack{r \in R_b \\ (\alpha,\beta) \in \supp(q)^2}}}\;\hat{B}_{r}(\alpha,i)
\end{align}
We bound the expectation of the right-hand side the descent methods, i.e., successive application of tower rule: $\Ex[\,\cdot\,] = \Ex[\,\Ex[\,\Ex[\,\Ex[\,\,\cdot \mid \calF_i] \mid  \hat\calF_{i-1}]\mid \calF_{i-1}] \mid  \dots \mid \calF_1]$. With each tower rule, the right-hand side becomes more complicated. Imagine developing $\prod_{b \in F}n_s^2(Y_b(q) - L)^2$ into a sum of products of ($\hat A$ and $\hat B$) aggregates, then each product contains at most two aggregates per repetition $r$. Consider a simple product of level-$i$ aggregates $aggr_{r_1}aggr'_{r_1}aggr_{r_2}aggr_{r_3}$ where $r_k$ indicates the repetition. When we take the expectation conditioned on $\calF_i$, the shared randomness of the atoms for the three repetitions $r_1$, $r_2$ and $r_3$ is fixed by $\calF_i$ so the conditional expectation is factored as 
\begin{align*}
\Ex[\,aggr_{r_1}aggr'_{r_1}aggr_{r_2}aggr_{r_3} \mid \calF_i] = {}& \Ex[\,aggr_{r_1}aggr'_{r_1}\mid \calF_i] \\
&\times \Ex[\,aggr_{r_2} \mid \calF_i] \\
&\times \Ex[\,aggr_{r_3} \mid \calF_i].
\end{align*}
On the right-hand side, we can express the factors for $r_2$ and $r_3$ as level-($i-1$) aggregates using Lemma~\ref{lemma:singleton_descent}. The first factor, for $r_1$, is a bit more complicated. Say $aggr_{r_1} = \hat A(\alpha,q,i) = \hat A(\alpha,q)$ and $aggr'_{r_1} = \hat A(\beta,q,i) = \hat A(\beta,q)$ for $\alpha \neq \beta$. The aggregates boil down to a single atom since they are for level $i$ and $q \in Q^i$. The two atoms are different so we can in fact do the descent and we get $\Ex[\,aggr_{r_1}aggr'_{r_1}\mid \calF_i] = A_{r_1}(\alpha,q,i-1)A_{r_1}(\beta,q,i-1)$. Now, $A_{r_1}(\alpha,q,i-1)$ and $A_{r_1}(\beta,q,i-1)$ may be aggregates of more than one atom (if $q$ is a $\times$ gate for instance). As long as the aggregates for the same repetition do not share any atom, we can do the descent. When some atoms are shared, something interesting happens. In our example, say for instance that $q$ is a $\times$ gate $q_1\times q_2$, and factor $\alpha = \alpha_1 \alpha_2$ and $\beta = \beta_1 \beta_2$, then $A_{r_1}(\alpha,q,i-1)A_{r_1}(\beta,q,i-1) = A_{r_1}(\alpha_1,q_1)A_{r_1}(\alpha_2,q_2)A_{r_1}(\beta_1,q_1)A_{r_1}(\beta_2,q_2)$. But suppose $\alpha_1 = \beta_1$, then the expression becomes $A_{r_1}(\alpha_1,q_1)^2A_{r_1}(\alpha_2,q_2)A_{r_1}(\beta_2,q_2)$ and, suddenly, we cannot pursue the descent. Since, by multilinearity, the circuits below $q_1$ and $q_2$ are independent we have $\Ex[A_{r_1}(\alpha,q,i-1)A_{r_1}(\beta,q,i-1) \mid \hat\calF_{i-1}] = \Ex[A_{r_1}(\alpha_1,q_1)^2 \mid \hat\calF_{i-1}]\,\,\Ex[A_{r_1}(\alpha_2,q_2)A_{r_1}(\beta_2,q_2)\mid \hat\calF_{i-1}]$, but we now have to deal with a second order moment before resuming the descent.

\paragraph{Spirit domination trick.} This is where the spirit comes to the rescue. Recalling the definition of an atom, our $A_{r_1}(\alpha_1,q_1)^2$ is in fact $p(q_1)^{-1}A_{r_1}(\alpha_1,q_1)$ and the spirit ensures that $p(q_1) \geq (1-\kappa)16n/|\supp(q_1)|$. So we can bound $p(q_1)^{-1}$ and pursue our descent: we have $\Ex[A_{r_1}(\alpha_1,q_1)^2 \mid \hat\calF_{i-1}] \leq \frac{|\supp(q_1)|}{(1-\kappa)16n}\Ex[A_{r_1}(\alpha_1,q_1) \mid \hat\calF_{i-1}]$ and we can handle the remaining conditional expectation. \\

So this is how the descent essentially works to bound $\Ex[\prod_{b \in F} (Y_b(q) - L)^2]$ from above. The descent is a successive application of the tower rule combined with a heavy use of conditional independence and the spirit domination trick to get rid of squared atoms. Each  spirit domination trick introduces some weight ($|\supp(q_1)|/(1-\kappa)16n$ in the example) that we carry until the end, that is, until the descent reaches effective height zero, where the expectations are computed exactly.\\

We now begin the formal argument. We isolate the last two terms of (\ref{eq:square_decomposition}) ; for $0 \leq j \leq i$, define
\begin{align*}
\hat V_{b,j} &:= \sum_{\mathclap{\substack{r_1\neq r_2 \in R_b^2 \\ (\alpha,\beta)}}}\hat{B}_{r_1}(\alpha,j)\hat{B}_{r_2}(\beta,j)
- \sum_{\mathclap{\substack{r \in R_b \\ (\alpha,\beta)}}}\;\hat{B}_{r}(\alpha,j)
\quad \text{ and } \\
V_{b,j} &:= \sum_{\mathclap{\substack{r_1\neq r_2 \in R_b^2 \\ (\alpha,\beta)}}}{B}_{r_1}(\alpha,j){B}_{r_2}(\beta,j)
- \sum_{\mathclap{\substack{r \in R_b \\ (\alpha,\beta)}}}\;{B}_{r}(\alpha,j).
\end{align*}
Next, we define the weights coming from the spirit domination trick. For a pair $(\alpha,\beta) \in \supp(q)^2$ with $\alpha \neq \beta$, let $M := \merge(\alpha,\beta)$ be its merge antichain (Section~\ref{sec:sampling_trees}); recall $M \subseteq V$, $q \notin M$, and every $m \in M$ has effective height less than $i$. Nodes in the merge antichain are those where the spirit domination trick fires. It is convenient to use two weights, one deterministic and one that is a random varibable:
\[
\sigma(m) := \frac{|\supp(m)|}{(1-\kappa)16n}
\,\, \text{ and } \,\,
w(m) := \frac{|\supp(m)|\; p(m)}{(1-\kappa)16n} = \sigma(m)\,p(m).
\]
By the spirit invariant (\ref{eq:spirit_invariant}), $w(m) \geq 1$ holds in $\As$ with probability $1$: for $m \in Q^{>0}$ because $p(m) \geq \frac{(1-\kappa)16n}{|\supp(m)|}$, and for $m \in Q^0 \cap V$ because $p(m) = \frac{16n}{|\supp(m)|}$ exactly, giving $w(m) = \frac{1}{1-\kappa}$. We further define $\sigma(q) := \frac{L}{(1-\kappa)16n}$; by Lemma~\ref{lemma:rho_lower_bound}, $\rho(q)^{-1} \leq \sigma(q)$ holds in $\As$ with probability~$1$. We use two weights because it is more convenient to apply the spirit domination trick in a reverse way. That is, we first dominate $\hat A_r(\alpha,q,i)\hat A_r(\beta,q,i)$ by $\Big(\prod_{m \in M} w(m)\Big)\, \hat A_r(\alpha,q,i)\hat A_r(\beta,q,i)$ and work with this later product. When during the descent we get to $\Big(\prod_{m \in M} w(m)\Big)\, \hat A_r(\alpha,q,j)\hat A_r(\beta,q,j)$ where some atom is shared by the two level-$j$ aggregates, this shared atom is for a node $m \in M$ and the spirit domination trick now removes the duplicate and replaces $w(m)$ by $\sigma(m)$.

Now we look at products of aggregates. The spirit domination trick makes that we do not always handle the product of $A_r(\alpha,q,j)A_r(\beta,q,j)$ (or $\hat A_r(\alpha,q,j)\hat A_r(\beta,q,j)$). When the two aggregates share some atoms, the domination trick fires and one atom is replaced by a weight, this happpens for atoms for nodes in the merge antichain $M$. At level $j$, $0 \leq j \leq i$, we define two sets of nodes:
\begin{align*}
D^{> j} &:= \{\hat q \in \cut_j(\beta,q) : \hat q \text{ lies at or below some } m \in M \text{ with } \eh(m) > j\},
\\
D^{\geq j} &:= \{\hat q \in \cut_j(\beta,q) : \hat q \text{ lies at or below some } m \in M \text{ with } \eh(m) \geq j\}.
\end{align*}
Nodes in these sets are shared by the sampling tree $\stree(\alpha,q)$ and $\stree(\beta,q)$. The nodes $\hat q$ in $D^{\geq j}$ are basically those such that $A_r(\hat q,\alpha_{\hat q})$ is in both aggregates $A_r(\alpha,q,j)$ and $A_r(\beta,q,j)$.
 
We replace $A_r(\alpha,q,j)A_r(\beta,q,j)$ and $\hat A_r(\alpha,q,j)\hat A_r(\beta,q,j)$ by
\begin{align*}
G_r(\alpha,\beta,j) &:= \left(\prod_{\substack{m \in M \\ \eh(m) > j}} \sigma(m)
\prod_{\substack{m \in M \\ \eh(m) \leq j}} w(m)\right) A_r(\alpha,q,j) \prod_{\hat q \in \cut_j(\beta,q)\setminus D^{> j}} A_r(\beta_{\hat q},\hat q),
\\
\hat G_r(\alpha,\beta,j) &:= \left(\prod_{\substack{m \in M \\ \eh(m) \geq j}} \sigma(m)
\prod_{\substack{m \in M \\ \eh(m) < j}} w(m)\right) \hat A_r(\alpha,q,j) \prod_{\substack{\hat q \in \cut_j(\beta,q)\setminus D^{\geq j} \\ \eh(\hat q) = j}} \hat A_r(\beta_{\hat q},\hat q) \prod_{\substack{\hat q \in \cut_j(\beta,q)\setminus D^{\geq j} \\ \eh(\hat q)  < j}} A_r(\beta_{\hat q},\hat q).
\end{align*}
In $G_r(\alpha,\beta,j)$ we find $A_r(\alpha,q,j)$ in its entirety but only some atoms of $A_r(\beta,q,j)$. Atoms for nodes $\hat q$ below a node $m$ of the merge antichain of effective height $k > j$ are missing: at level $k$, the spirit domination trick was used and one then atom for $m$ got replaced by $\sigma(m)$. The atoms for nodes $\hat q$ that are exactly on the merge antichain and have effective height $j$ are still there, and they are in fact in both $A_r(\alpha,q,j)$ and in $\prod_{\hat q \in \cut_j(\beta,q)\setminus D^{> j}} A_r(\beta_{\hat q},\hat q)$. The are replaced by $\sigma$ weights in $\hat G_r(\alpha,\beta,j)$.

At the top level $j = i$ we have $\cut_i = \{q\}$, no merge node has $\eh(m) \geq i$, and $D^{\geq i} = \emptyset$ so, since all $w(m) \geq 1$ and the atoms are non-negative
\begin{align*}
\hat G_r(\alpha,\beta,i) &= \Big(\prod_{m \in M} w(m)\Big)\, \hat A_r(\alpha,q)\hat A_r(\beta,q) \\
&\geq \hat A_r(\alpha,q)\hat A_r(\beta,q) \quad \text{w.p.\ } 1 \text{ in } \As.
\end{align*}
Define, for $r \in R_b$ and $0 \leq j \leq i$,
\[
\hat T_r(\alpha,\beta,j) :=
\begin{cases}
\hat G_r(\alpha,\beta,j) - \hat A_r(\beta,q,j) & \text{ if } \alpha \neq \beta,
\\
(\sigma(q) - 1)\, \hat A_r(\alpha,q,j) & \text{ if } \alpha = \beta,
\end{cases}
\]
and $T_r(\alpha,\beta,j)$ analogously with unhatted $G$ and $A$. For the case $\alpha = \beta$, note that $\hat A_r(\alpha,q)^2 = \rho(q)^{-1}\hat A_r(\alpha,q) \leq \sigma(q) \hat A_r(\alpha,q)$, so in all cases
\begin{equation}\label{eq:domination}
\begin{split}
\hat{A}_{r}(\alpha,q)\hat{A}_{r}(\beta,q) - \hat{A}_{r}(\beta,q) &\leq \hat T_r(\alpha,\beta,i) \quad \text{w.p. } 1 \text{ in } \As.
\end{split}
\end{equation}
Finally define, for $0 \leq j \leq i$:
\begin{align*}
\hat N_{b,j} &:= \sum_{r \in R_b} \sum_{(\alpha,\beta) \in \supp(q)^2} \hat T_r(\alpha,\beta,j),
\quad
\text{and} \\
N_{b,j} &:= \sum_{r \in R_b} \sum_{(\alpha,\beta) \in \supp(q)^2} T_r(\alpha,\beta,j).
\end{align*}
By (\ref{eq:square_decomposition}) and (\ref{eq:domination}), and since $n_s^2(Y_{b}(b)-L)^2 \geq 0$,
\begin{equation}\label{eq:block_domination}
0 \;\leq\; n_s^2 (Y_{b}(b) - L)^2 \;\leq\; \hat N_{b,i} + \hat V_{b,i}  \quad\text{w.p. } 1 \text{ in } \As,
\end{equation}
so that
\begin{equation}\label{eq:product_domination}
\Ex\left[\prod_{b \in F} (Y_{b}(b) - L)^2\right] \leq \frac{1}{n_s^{2|F|}}\,\Ex\left[\prod_{b \in F} \big(\hat N_{b,i} + \hat V_{b,i}\big)\right].
\end{equation}

\paragraph{Descent method: induction.} The next two lemmas are the inductive part of the descent.

\begin{lemma}\label{lemma:pair_descent}
Let $(\alpha,\beta) \in \supp(q)^2$, $r \in [\nsnt]$ and $0 < j \leq i$. Then, in $\As$,
\begin{align*}
\Ex[G_r(\alpha,\beta,j) \mid \hat\calF_j] &= \hat G_r(\alpha,\beta,j)
\quad \text{ and } \\
\Ex[\hat G_r(\alpha,\beta,j) \mid \calF_j] &= G_r(\alpha,\beta,j-1),
\end{align*}
and consequently $\Ex[T_r(\alpha,\beta,j) \mid \hat\calF_j] = \hat T_r(\alpha,\beta,j)$ and $\Ex[\hat T_r(\alpha,\beta,j) \mid \calF_j] = T_r(\alpha,\beta,j-1)$.
\end{lemma}
\leanref[split at the block level: the ascending crux is \texttt{cond\_Nof\_ae}, the descending one \texttt{cond\_Nhatof\_ae''}, resting on the per-atom hat identities \texttt{cond\_atom\_Fhat}/\texttt{cond\_atom\_pair\_Fhat}. The DAG-shared square handling generalizes the paper's tree split (see \texttt{PAPER-MAPPING.md})]{cond\_Nof\_ae}{ApproxDNNF/Analysis/SecondMoment/CondMergeHinHout4.lean}
\begin{proof}
When $\alpha = \beta$ the coefficient $\sigma(q) - 1$ is deterministic and the claims are Lemma~\ref{lemma:singleton_descent}. Assume $\alpha \neq \beta$ and let $M = \merge(\alpha,\beta)$.

\emph{First identity.} All weight factors of $G_r(\alpha,\beta,j)$ are fixed by $\hat\calF_j$: the $\sigma(m)$ are deterministic, and $w(m)$ with $\eh(m) \leq j$ involves $p(m)$, which is fixed by $\hat\calF_{\eh(m)} \subseteq \hat\calF_j$. Likewise the atoms at nodes of effective height $< j$ are fixed by $\calF_j$. The remaining factors are atoms $A_r(\gamma,\hat q)$ at nodes $\hat q \in Q^j$ appearing in the cuts. Conditioned on $\hat\calF_j$, the events $\gamma \in S^r(\hat q)$ are determined by the coins of the operations $\reduce\big(\widehat S^r(\hat q),\frac{p(\hat q)}{\rho(\hat q)}\big)$, which are independent across distinct pairs $(\hat q,\gamma)$; moreover $\Ex[A_r(\gamma,\hat q) \mid \hat\calF_j] = \hat A_r(\gamma,\hat q)$ and, for the squared factors at merge nodes $m$ with $\eh(m) = j$ present in both cuts,
\begin{align*}
\Ex[A_r(\alpha_m,m)^2 \mid \hat\calF_j] &= \frac{1}{p(m)^2}\,\Ex[\mathbbm{1}_{\alpha_m \in S^r(m)} \mid \hat\calF_j] 
= \frac{1}{p(m)}\,\hat A_r(\alpha_m,m).
\end{align*}
Thus, taking $\Ex[\,\cdot \mid \hat\calF_j]$: each unshared level-$j$ atom becomes its hatted version; each squared factor $w(m)A_r(\alpha_m,m)^2$ with $\eh(m) = j$ becomes $\frac{w(m)}{p(m)}\hat A_r(\alpha_m,m) = \sigma(m)\hat A_r(\alpha_m,m)$.
The result is $\hat G_r(\alpha,\beta,j)$.

\emph{Second identity.} In $\hat G_r(\alpha,\beta,j)$, all weights are fixed by $\calF_j$ ($w(m)$ appears only for $\eh(m) < j$, and $p(m)$ is then fixed by $\calF_{\eh(m)+1} \subseteq \calF_j$), and all atom factors are at \emph{pairwise distinct} pairs (node, monomial): the second copies of the atoms at or below merge nodes $m$ with $\eh(m) \geq j$ have been removed by $D^{\geq j}$, and any remaining common node carries different monomial restrictions of $\alpha$ and $\beta$. Conditioned on $\calF_j$, the hatted atoms at level-$j$ nodes are determined by the coins of the $\reduce$ operations inside $\OrEstimateSample$ (for $+$ nodes) or are $\calF_j$-fixed constructions for $\times$ nodes, and these coins are independent across distinct pairs (node, monomial). Applying the per-factor computations of Lemma~\ref{lemma:singleton_descent} replaces every level-$j$ node in the two cuts by its children in the respective sampling tree, turning $\cut_j$ into $\cut_{j-1}$ on both sides. It remains to check the bookkeeping: no merge node has $\eh(m) = j$ pending anymore in $\hat G_r(\alpha,\beta,j)$ (those already switched to $\sigma$), so the weight regimes of $\hat G_r(\alpha,\beta,j)$ coincide with those of $G_r(\alpha,\beta,j-1)$; and the region $D^{\geq j}$ expands to $D^{> j-1}$: a node of $\cut_{j-1}(\beta,q)$ lies at or below some $m \in M$ with $\eh(m) > j - 1$ if and only if it descends from a node of $\cut_j(\beta,q)$ with the same property (merge nodes $m$ with $\eh(m) = j - 1$ have their parents in the cuts at level $j-1$ or above, and their weight is still $w$ on both sides, consistently). The result is $G_r(\alpha,\beta,j-1)$.
\end{proof}

\begin{lemma}\label{lemma:induction_lemma}
For every $0 < j \leq i$ and $F \subseteq [n_t]$, in $\As$:
\begin{align*}
\Ex\left[\prod_{b \in F}(N_{b,j} + V_{b,j})\right] &= \Ex\left[\prod_{b \in F}(\hat N_{b,j} + \hat V_{b,j})\right] = \Ex\left[\prod_{b \in F}( N_{b,j-1} + V_{b,j-1})\right].
\end{align*}
\end{lemma}
\leanref[the abstract two-identity descent; the concrete $N/V$ block fields are discharged in \texttt{NVModel}/\texttt{NVSecondMoment}. At the self-estimating instance the block independence is only \emph{relative} (the median-of-means pools every repetition), handled by \texttt{SpiritBlockLocal}]{SecondMoment.induction\_lemma}{ApproxDNNF/Analysis/SecondMoment/Descent.lean}
\begin{proof}
By the tower rule, $\Ex[\prod_{b}(N_{b,j} + V_{b,j})] = \Ex[\Ex[\prod_{b} (N_{b,j} + V_{b,j}) \mid \hat\calF_j ]]$. Conditioned on $\hat\calF_j$, the variables $(N_{b,j} + V_{b,j})_{b \in F}$ are mutually independent: all coefficients appearing in them are fixed by $\hat\calF_j$, and the remaining randomness of the block $b$ consists of the coins of $\reduce$ operations for the repetitions $r \in R_b$, which are disjoint across blocks. Hence the conditional expectation of the product is the product of the conditional expectations, and it suffices to show $\Ex[N_{b,j} + V_{b,j} \mid \hat\calF_j] = \hat N_{b,j} + \hat V_{b,j}$; this follows termwise, by linearity, from Lemma~\ref{lemma:pair_descent} (for the $T$ terms), Lemma~\ref{lemma:singleton_descent} (for the $B$ terms, since $\Ex[B_r(\alpha,j)\mid\hat\calF_j] = \hat B_r(\alpha,j)$), and, for the products $B_{r_1}(\alpha,j)B_{r_2}(\beta,j)$ with $r_1 \neq r_2$, the conditional independence of the coins of distinct repetitions, which gives $\Ex[B_{r_1}(\alpha,j)B_{r_2}(\beta,j)\mid\hat\calF_j] = \hat B_{r_1}(\alpha,j)\hat B_{r_2}(\beta,j)$. The second equality is proven identically, conditioning on $\calF_j$ and using the second halves of Lemmas~\ref{lemma:pair_descent} and~\ref{lemma:singleton_descent}.
\end{proof}

\paragraph{Descent method: base case.} Iterating Lemma~\ref{lemma:induction_lemma} from (\ref{eq:product_domination}) gives
\begin{equation}\label{eq:down_to_zero}
\Ex\left[\prod_{b \in F} \big(\hat N_{b,i} + \hat V_{b,i}\big)\right] = \Ex\left[\prod_{b \in F} \big( N_{b,0} + V_{b,0}\big)\right].
\end{equation}
At level $0$, the only randomness left in $N_{b,0} + V_{b,0}$ consists of the coins of the $\reduce(\supp(\hat q),p(\hat q))$ operations at the nodes $\hat q \in Q^0 \cap V$ appearing in the cuts, for the repetitions $r \in R_b$; the probabilities $p(\hat q)$ are \emph{deterministic} for these nodes, and so are all the weights. Consequently the variables $(N_{b,0}+V_{b,0})_{b\in F}$ are mutually independent and
\begin{equation}\label{eq:base_factorization}
\Ex\left[\prod_{b \in F} \big( N_{b,0} + V_{b,0}\big)\right] = \prod_{b \in F} \big(\Ex[N_{b,0}] + \Ex[V_{b,0}]\big).
\end{equation}
The coins at level $0$ are independent across distinct pairs (node, monomial) and across repetitions, and each level-$0$ atom has expectation $1$, so $\Ex[B_r(\alpha,0)] = 0$ and $\Ex[B_{r_1}(\alpha,0)B_{r_2}(\beta,0)] = 0$ for $r_1 \neq r_2$, giving $\Ex[V_{b,0}] = 0$. For $N_{b,0}$, consider $T_r(\alpha,\beta,0)$ with $\alpha \neq \beta$ and $M = \merge(\alpha,\beta)$. In $G_r(\alpha,\beta,0)$, the merge nodes with $\eh(m) > 0$ contribute their deterministic $\sigma(m)$, and their subtrees contribute single copies of level-$0$ atoms, each of expectation $1$; the merge nodes with $\eh(m) = 0$ (which lie in both cuts) contribute $w(m)\,A_r(\alpha_m,m)^2$, and $\Ex[A_r(\alpha_m,m)^2] = p(m)^{-1}$, so their expected contribution is $\frac{w(m)}{p(m)} = \sigma(m)$; all remaining atoms are at pairwise distinct pairs (node, monomial) and contribute $1$. By independence of the level-$0$ coins,
\begin{align*}
\Ex[T_r(\alpha,\beta,0)] &= \prod_{m \in \merge(\alpha,\beta)} \sigma(m) \; - \; 1,
\quad \text{ and } \quad \Ex[T_r(\alpha,\alpha,0)] = \sigma(q) - 1 .
\end{align*}
Summing over the pairs, and using the partition of $\supp(q)\setminus\{\alpha\}$ into the classes $\Iv(\alpha,q,\tau)$
\begin{align*}
\sum_{\beta \neq \alpha} \Big(\prod_{m \in \merge(\alpha,\beta)}\sigma(m) - 1\Big)
&= \sum_{\tau \neq \{q\}} |\Iv(\alpha,q,\tau)|\Big(\prod_{m \in \tau}\sigma(m) - 1\Big)
\end{align*}
Since $\kappa \leq \frac12$, we have that $\sigma(m) \leq \frac{|\supp(m)|}{8n}$. By Lemma~\ref{lemma:antichain_lemma_V}, 
$
|I_V(\alpha,q,\tau)|\prod_{m \in \tau}|\supp(m)| \leq L
$
So 
$$
|I_V(\alpha,q,\tau)|\prod_{m \in \tau}\sigma(m) \leq \frac{L}{(8n)^{|\tau|}}
$$
The sampling tree $\stree(\alpha,q)$ has at most $4n$ nodes (Lemma~\ref{lemma:3n_nodes_max}), so there are at most $\binom{4n}{\ell}$ antichains of size $\ell$. Hence the sum is at most
    \begin{align*}
       \sum_{\tau \neq \{q\}} |\Iv(\alpha,q,\tau)|\Big(\prod_{m \in \tau}\sigma(m) - 1\Big) &\leq  \sum_{\ell > 0}\binom{4n}{\ell}\frac{L}{(8n)^\ell} \\
       &= \left(\left(1 + \frac{1}{8n}\right)^{4n}-1\right)L \leq (e^{1/2}-1)L. \qedhere
\end{align*}
Adding the term $\sigma(q) - 1 \leq \frac{L}{8n}$ and summing over $\alpha \in \supp(q)$ and $r \in R_b$:
\begin{align}\label{eq:base_bound}
\Ex[N_{b,0}] &\leq n_s\, L\left(\big(e^{1/2}-1\big)L + 1 + \frac{L}{8n}\right) \\
&\leq n_s L^2\left(e^{1/2}-1 + \frac{1}{32n} + \frac{1}{8n}\right) \leq \frac{3}{4}\, n_s L^2,
\end{align}
using $L \geq 16n|\calP|^2 \geq 32n$ and $e^{1/2} - 1 \leq 0.6488$, so that the parenthesis is at most $0.6488 + \frac{5}{32} \cdot \frac1n \leq \frac34$ for $n \geq 2$ (for $n = 1$ every node of $\calP$ is in $Q^0$ and there is nothing to prove). Note also that $N_{b,0} + V_{b,0} \geq 0$: by (\ref{eq:down_to_zero}) applied with $F = \{b\}$ and conditionally, $N_{b,0} + V_{b,0}$ is obtained from the non-negative variable in (\ref{eq:block_domination}) by iterated conditional expectations, hence $\Ex[N_{b,0}]+\Ex[V_{b,0}] \geq 0$, and (\ref{eq:base_factorization}) applies with all factors non-negative.

Combining (\ref{eq:product_domination}), (\ref{eq:down_to_zero}), (\ref{eq:base_factorization}) and (\ref{eq:base_bound}):
\[
\Ex\left[\prod_{b \in F} (Y_{b}(b) - L)^2\right] \leq \left(\frac{3L^2}{4n_s}\right)^{|F|},
\]
which, plugged into (\ref{eq:markov_product}), gives
$
\Pr\left[\bigcap_{b \in F} |Y_{b}(b) - L| \geq \tfrac{\kappa}{2}L\right] \leq \big(\tfrac{3}{\kappa^2 n_s}\big)^{|F|} \leq 6^{-|F|}
$
and concludes the proof of Lemma~\ref{lemma:bound_proba_AND_event}. 

\subsection{The Sample Sets Stay Small: Proof of Lemma~\ref{lemma:proba_S(q)}}

Using Lemma~\ref{lemma:proba_p(q)} (which was in fact proven with the bound $1/16$):
\begin{align}\label{eq:decompose_for_number_of_sample}
\Pr_{\Au}\left[\sum_{\substack{r \in [\nsnt] \\ q\in Q}} |S^r(q)| \geq \theta\right] \leq{}&
\Pr_{\Au}\left[\sum_{\substack{r \in [\nsnt] \\ q\in Q}} |S^r(q)| \geq \theta \text{ and } \bigcap_{q' \in Q^{>0}} p(q') \in \Delta(q') \right]
+ \frac{1}{16}.
\end{align}
By Markov's inequality, the first term on the right-hand side is at most
\begin{align}\label{eq:markov_bound_for_number_of_sample}
\frac{1}{\theta} \sum_{r,q}\Ex\left[
|S^r(q)|\,\prod_{q' \in Q^{>0}}\mathbbm{1}_{p(q') \in \Delta(q')}
\right]
\leq
\frac{1}{\theta} \Bigg(\sum_{\substack{r,\, q \in Q^0}}\Ex\left[|S^r(q)|\right]  + \sum_{\substack{r,\, q\in Q^{>0}}}\Ex\left[
|S^r(q)|\,\mathbbm{1}_{p(q) \in \Delta(q)}
\right]\Bigg).
\end{align}
For $q \in Q^0$: $\Ex[|S^r(q)|] = p(q)|\supp(q)| = \min(|\supp(q)|,16n) \leq 16n$. For $q \in Q^{>0}$, writing $|S^r(q)| = \sum_{\alpha} p(q) A_r(\alpha,q)$ and bounding $p(q)\,\mathbbm{1}_{p(q) \in \Delta(q)} \leq \frac{(1+\kappa)16n}{|\supp(q)|}$, Lemma~\ref{lemma:atoms_have_expectation_one} (valid in $\Au$) gives
\begin{align*}
\Ex\left[|S^r(q)|\,\mathbbm{1}_{p(q) \in \Delta(q)}\right]
&\leq \frac{(1+\kappa)16n}{|\supp(q)|}
\sum_{\alpha \in \supp(q)}\Ex[A_r(\alpha,q)] = (1+\kappa)16n.
\end{align*}
Substituting into (\ref{eq:markov_bound_for_number_of_sample}) and (\ref{eq:decompose_for_number_of_sample}), and using $\theta \geq 256(1+\kappa)n\,n_sn_t|\calP|$:
\[
\Pr_{\Au}\left[\sum_{r,q}|S^r(q)| \geq \theta\right] \leq
\frac{(1+\kappa)16n\; \nsnt\, |\calP|}{\theta} + \frac{1}{16}\leq \frac{1}{16} + \frac{1}{16} = \frac{1}{8}. \qed
\]

\clearpage
\subsection*{Disclosure of Use of AI in Research}

The authors developed the algorithms presented in this paper. The mathematical proofs were developed with some help from an AI assistant which was instructed to follow the proofs that we wrote in earlier work. One of the main outcome from our interaction with AI is the conditional expectation descent method. We then sought to use AI for the initial writing of TeX but were not satisfied with the result, we thus focused on making the paper understandable to humans.

\subsection*{Acknowledgements}
Our collaboration in the context of this project was initiated at the Dagstuhl Seminar 24171: {\em Automated Synthesis: Functional, Reactive and Beyond}. We are profundly grateful to Antoine Amarilli, Marcelo Arenas, Supratik Chakraborty and Alejandra Schild for being so generous with their time during the Dagstuhl Seminar 26221: {\em
Knowledge Compilation in Artificial Intelligence, Databases, and Formal Methods}; the paper owes much of its present form to the rigorous feedback we received over the three long evenings they devoted to hearing us explain our proof. We acknowledge the support of the Natural Sciences and Engineering Research Council of Canada (NSERC) [RGPIN-2024-05956]. De Colnet was supported by the Netherlands Organization for Scientific Research (NWO/OCW) as
part of \emph{Quantum Limits} (project number SUMMIT.1.1016).

\newcommand{\etalchar}[1]{$^{#1}$}

\end{document}